%% file: iclr_camera_ready.tex
\documentclass{article} 
\usepackage{iclr2027_conference,times}

\input{math_commands.tex}

\usepackage{hyperref}
\usepackage{url}

\usepackage{amsmath,amssymb,bm, amsthm}
\usepackage{booktabs}
\usepackage{enumitem}
\usepackage{xcolor}
\usepackage{multirow}
\usepackage{colortbl}
\usepackage{graphicx}

\usepackage{wrapfig}
\usepackage[linesnumbered,ruled]{algorithm2e}
\IncMargin{1.2em}

\SetNlSty{nlscriptbf}{}{}

\newtheorem{proposition}{Proposition}

\usepackage{pifont}
\newcommand{\cmark}{\ding{51}}%
\newcommand{\xmark}{\ding{55}}%

\definecolor{reviseblue}{rgb}{0.21,0.49,0.74}
\newcommand{\revise}[1]{\textcolor{black}{#1}}

\setlist{nosep}

\title{LegoMark: Efficient and Traceable Black-Box Watermarks for Federated Fine-Tuning}

\author{Jiahao Xu$^{1,2}$\thanks{This work was done during an internship at Oak Ridge National Laboratory.} \ \quad  Rui Hu$^1$ \quad  Zikai Zhang$^1$ \quad Olivera Kotevska$^2$ \\
$^1$ University of Nevada, Reno \\ 
$^2$ Oak Ridge National Laboratory\\
\texttt{\{jiahaox, ruihu, zikaiz\}@unr.edu, kotevskao@ornl.gov} \\
}

\iclrfinalcopy 
\begin{document}

\maketitle

\begin{abstract}
Federated fine-tuning (FFT) enables clients to collaboratively adapt a large language model to downstream tasks without sharing their local data, but clients may redistribute the trained adapters without authorization. Existing traceable black-box watermarks identify the source of a leaked model through its outputs, but injecting and verifying a distinct watermark for every client incurs costs that grow linearly with the client population $n$. We propose \textsc{LegoMark}, a watermarking method for FFT that constructs client-specific watermarks by composing shared watermark bases. The server encodes each client's identity with a unique non-zero binary message, learns one watermark base for each bit position, and combines the bases selected by the active positions of the message, reducing both the number of injection procedures per round and the number of watermark datasets queried per suspect model from $\Theta(n)$ to $\Theta(\log n)$. To address interference when independently trained bases are combined, we introduce composition-aware refinement that optimizes each watermark base to survive when combined with other bases. 
Motivated by an empirical asymmetry in decoding errors that is well approximated by a Z-channel, whereby active bits may be lost while inactive bits are essentially never activated, we adopt a constant-weight codebook in which all messages share the same number of active bits. Under this approximation, a damaged message cannot match any valid one, so active-bit losses lead to withheld attribution rather than misattribution.
Extensive experiments show that \textsc{LegoMark} preserves main-task accuracy while achieving a high attribution rate and never misattributes under the evaluated post-processing attacks. At $n=100$, it reduces the wall-clock injection time per round by $4.4\times$ and the verification time per suspect adapter by $12.3\times$ compared to the state-of-the-art method TraMark. 
The code is available at \url{https://github.com/JiiahaoXU/LegoMark}.
\end{abstract}

\section{Introduction}
Federated fine-tuning (FFT) of large language models (LLMs) has recently emerged as an effective training paradigm.
By incorporating parameter-efficient methods such as low-rank adaptation (LoRA)~\citep{LoRA}, FFT achieves strong performance across a wide range of tasks while keeping sensitive data local~\citep{flora,flexlora,PLora}.
In LoRA-based FFT, a central server maintains a shared LoRA adapter, which consists of trainable low-rank matrices inserted into target modules in a frozen LLM backbone. In each communication round, the server distributes the current adapter to the participating clients. Each client performs local training and returns its updated adapter, after which the server aggregates the received adapters for the next round of training. In FFT, the LLM backbone is typically a publicly available pre-trained model~\citep{llama2,qwen2}. It remains frozen throughout fine-tuning, so the task-specific knowledge acquired is primarily concentrated in the adapter. In a typical collaboration, such as hospitals jointly fine-tuning a medical assistant, each participant may use the jointly trained adapter in its own services but may not transfer it to, or serve it through, third parties. A malicious client can nevertheless redistribute an adapter it holds, whether received from the server or retained from its own local training, to a third party, which can attach it to the same public backbone or merge it into the backbone for deployment. Such unauthorized redistribution compromises the collective interests of the other participants and raises serious model leakage concerns~\citep{li2022fedipr}.

Recent work has studied model watermarking as a means of mitigating model leakage in Federated Learning (FL) and FFT~\citep{lansari2023federated}. Such a scheme consists of an injection procedure that embeds a watermark into the model and a verification procedure that later recovers the watermark from a suspect model. Existing watermarks are commonly categorized by the access that the verification step requires.
A \textit{white-box watermark} requires internal access to the suspect model for
verification~\citep{uchida2017embedding}.
In contrast, a \textit{black-box watermark} can be verified through model outputs alone~\citep{adi2018turning}. Such a watermark can be embedded by training the model to produce a predefined target response whenever a secret trigger is present. The training uses a \emph{watermark dataset} consisting of inputs that contain the trigger and are paired with the target response. Verification then queries a suspect model using inputs containing the trigger and checks whether it returns the target response. In FL, WAFFLE~\citep{waffle} embeds a shared watermark into the global model by training the model on a synthesized watermark dataset, enabling black-box ownership verification.
We focus on black-box watermarking in this work because a leaked model may be deployed behind an inference API that exposes its outputs only.

For leakage tracing, however, ownership verification alone is insufficient. A shared watermark, such as that used by WAFFLE, can establish ownership but cannot distinguish among clients to identify the source client. Client-level traceability, therefore, requires each client's model to carry a distinguishable watermark.
FedTracker~\citep{shao2024fedtracker} supports client attribution by embedding a distinct bit string into each client's model, but its verification requires access to model parameters.
EmbTracker~\citep{embtracker} enables black-box traceability by replacing the embedding vector of an identity-derived trigger token with a pre-trained watermark embedding before distributing the model. However, its identity signal resides in the embedding layer of the frozen backbone rather than in the trainable LoRA adapter, so the watermark protects the model instance instead of the adapter that clients actually train and exchange.
TraMark~\citep{tramark} enables black-box client-level attribution by assigning each client a distinct trigger and a corresponding watermark dataset. Injecting these watermarks, however, requires a separate training run per client, and verification requires querying all $n$ watermark datasets and selecting the trigger that elicits the strongest response. The watermarking overhead therefore grows as $\Theta(n)$ in both optimizer steps per round and queries per suspect model. This bottleneck is structural: it stems from the one-to-one association between client identities and independently learned watermarks, which share nothing across clients. This motivates us to seek a method whose cost grows sublinearly in $n$ while preserving client-level traceability. We provide a more detailed discussion of related work and its cost in Appendix~\ref{app:related_works}. 

We propose \textsc{LegoMark}, a traceable black-box watermarking method that constructs client-specific watermarks by composing shared watermark bases learned by the server. As with Lego bricks, a small set of reusable bases can be assembled into many distinct client watermarks. Specifically, the server encodes the identity of each client with a unique $b$-bit binary message and prepares a distinct base watermark dataset for each bit position, from which it learns one \emph{watermark base}. The watermark of a client is then constructed by composing the bases corresponding to the \emph{active} bits of its message, i.e., the positions with a $\mathtt{1}$. During verification, each base watermark dataset is queried once and decodes its own bit, so a single pass over the $b$ datasets recovers the entire message, which the server matches against the codebook for client attribution. Because $b=\Theta(\log n)$, this design reduces the number of watermark training runs per round and the number of datasets queried per suspect model from $n$ to $b$. The watermarking overhead thus grows \textit{logarithmically} rather than linearly in the client population.

However, independently trained watermark bases may interfere with one another when combined. 
We therefore introduce \emph{composition-aware refinement}, which cyclically trains each base inside a composed adapter that already carries the other bases selected by a client's message. This encourages every base to preserve its behavior after composition.
Beyond accurate decoding, reliable tracing also requires avoiding misattribution when post-processing weakens the watermark in the leaked model. We observe an asymmetry in watermark decoding: active bits may be lost as watermark signals weaken ($\mathtt{1}\to\mathtt{0}$), whereas inactive bits are essentially never activated ($\mathtt{0}\not\to\mathtt{1}$). This empirical asymmetry motivates a Z-channel approximation, which \textsc{LegoMark} exploits by preparing messages that all carry the same number of active bits. Under the Z-channel model, any $\mathtt{1}\to\mathtt{0}$ decoding error reduces the number of active bits, so the recovered message cannot match another client's message and the verifier withholds attribution. Our contributions are summarized as follows.

\begin{itemize}[leftmargin=*]
\item We propose \textsc{LegoMark}, a traceable black-box watermarking framework for FFT that constructs client-specific watermarks by composing a shared pool of $b=\Theta(\log n)$ watermark bases. This compositional design reduces both the number of watermark injection procedures per round and the number of watermark datasets queried per suspect model from $\Theta(n)$ to $\Theta(\log n)$.

\item We identify composition interference among independently trained
watermark bases and introduce \emph{composition-aware refinement}.
By optimizing each watermark base within its intended client-specific
compositions, this refinement enables accurate bit decoding
after composition.

\item We identify an empirical asymmetry in watermark decoding and
approximate the observed decoding errors using a Z-channel. Under this model, we show that preparing messages with the same Hamming weight prevents misattribution, as any loss of active bits lowers the weight of the decoded message and is therefore detected via weight check.

\item Extensive experiments demonstrate that \textsc{LegoMark} has limited average impact on main-task accuracy and enables reliable client attribution, with injection and verification speedups of $4.4\times$ and $12.3\times$, respectively, over TraMark at $n=100$. Across all evaluated post-processing methods, \textsc{LegoMark} exhibits zero misattribution.
\end{itemize}

\section{Background and System Settings}
\label{sec:system}

\textbf{Federated Fine-Tuning (FFT).} We consider an FFT system with full participation by default, consisting of a central server and $n$ clients, where client $i\in[n]$ holds a private local dataset $\mathcal{D}_i$ and takes part in every communication round. All clients share a transformer-based pre-trained backbone $\bm{\phi}$, which remains frozen throughout FFT. Following LoRA, for each target module $W\in\mathbb{R}^{d_1\times d_2}$ in a set $\mathcal{W}$ (e.g., the query projection matrices), we freeze $W$ and introduce a trainable low-rank update, giving the effective weight $W' = W + B_W A_W$, where $B_W\in\mathbb{R}^{d_1\times r}$, $A_W\in\mathbb{R}^{r\times d_2}$, and $r\ll\min(d_1,d_2)$. We denote all trainable LoRA parameters by $\bm{\theta} := \left\{(A_W,B_W)\right\}_{W\in\mathcal{W}}$, such that $|\bm{\theta}|\ll|\bm{\phi}|$. The standard FFT objective is $\min_{\bm{\theta}}\ \mathcal{L}(\bm{\theta}) := \sum_{i=1}^{n} p_i\mathcal{L}_i(\bm{\theta};\bm{\phi})$, with $\mathcal{L}_i(\bm{\theta};\bm{\phi}) = \mathbb{E}_{x\sim\mathcal{D}_i} \left[ \ell(\bm{\theta};\bm{\phi},x) \right]$, where $p_i=|\mathcal{D}_i|/\sum_j|\mathcal{D}_j|$ and $\ell(\cdot\,;\cdot,\cdot)$ denotes the per-sample training loss. Under a standard FFT protocol such as FedAvg~\citep{FL_OG}, the server broadcasts the latest adapter $\bm{\theta}^{t-1}$ to all clients in communication round $t$; each client $i$ then performs $E$ local training epochs on $\mathcal{D}_i$ and returns its locally updated adapter $\tilde{\bm{\theta}}^t_i$, which the server aggregates into a refined $\bm{\theta}^t$. Since $\bm{\phi}$ remains frozen, only the LoRA parameters are communicated between the server and the clients.

\textbf{Traceable Black-Box Watermarking.}
We consider a black-box watermarking scheme
$\mathsf{S}=(\mathsf{I},\mathsf{V})$, where the injection
procedure $\mathsf{I}$ produces personalized watermarked adapters
$\{\bm{\theta}_i\}_{i=1}^{n}$.
The verification procedure $\mathsf{V}$ uses only a suspect model's generated outputs
to identify its source client or withhold attribution when the evidence
is insufficient. Clients perform local main-task training, while the server handles
aggregation and watermark injection, keeping the watermark datasets private.
Such a scheme should satisfy four properties, which we formalize below.

\emph{Fidelity and Traceability.}
Watermarking should preserve main-task performance while ensuring traceability.
Let $\mathcal{D}^{\mathrm{wm}}_i$ denote client $i$'s watermark dataset, with associated watermark loss
$\mathcal{L}^{\text{wm}}_i(\bm{\theta}_i;\bm{\phi})
=
\mathbb{E}_{z\sim\mathcal{D}^{\text{wm}}_i}
\left[\ell(\bm{\theta}_i;\bm{\phi},z)\right]$.
We summarize these training goals through the objective $\mathcal{J}(\mathsf{S})
=
\sum_{i=1}^{n}p_i
\left[
\mathcal{L}(\bm{\theta}_i)
+
\mathcal{L}^{\text{wm}}_i(\bm{\theta}_i;\bm{\phi})
\right],$
where $\mathcal{L}$ is the global main-task loss defined above.
The first term encourages fidelity, while the second promotes
watermarking in support of traceability.

\emph{Attribution Reliability.} A small value of $\mathcal{J}(\mathsf{S})$ does not by itself ensure reliable attribution. Post-processing may weaken the strength of the watermark in a leaked model and cause the decoded watermark to match another client's identity. We regard such misattribution as more costly than withholding attribution, as it accuses an innocent client. The verifier $\mathsf{V}$ should therefore be able to withhold attribution when the evidence is insufficient or ambiguous.

\emph{Efficiency.} The server performs all watermark injection and verification, so a scheme $\mathsf{S}$ is practical only if the injection and verification costs grow slowly with the number of clients. We consider two quantities: the injection cost $C_{\text{inj}}$, measured by the number of watermark injection procedures, each a separate training run, performed by the server per communication round, and the verification cost $C_{\text{ver}}$, measured by the number of watermark datasets queried per suspect model. 
Our goal is to achieve $C_{\text{inj}}$ and $C_{\text{ver}}$ sublinear in $n$ while preserving fidelity, traceability, and attribution reliability.

\textbf{Threat Model.} Following prior work~\citep{shao2024fedtracker,tramark}, we consider single-source model leakage and exclude multi-client collusion.
Clients follow the prescribed FFT protocol, but one or more clients may independently redistribute an adapter they hold at any point during or after training, namely an adapter received from the server in any round or an adapter retained from local training. Each leaked model originates from one client's adapter. An adversarial client has access to the shared backbone, its own local data, and the adapters it receives and trains, but not to other clients' adapters or the server's private watermark datasets. Before deployment, the adversary may post-process the adapter through additional fine-tuning, pruning, or quantization.

\textbf{Defense Model.} The central server acts as both the defender and the verifier and is assumed to be honest and uncompromised. It receives and aggregates clients' adapters without accessing clients' private datasets. As the defender, it embeds client-specific watermarks into the adapters distributed to clients. As the verifier, it accesses a suspect model only through an inference API, observing the generated outputs without accessing model parameters or hidden states. The verification objective is to identify the source client while avoiding incorrect attribution. Accordingly, the verifier must withhold attribution when the evidence does not satisfy its verification rule, returning abstention or non-detection as appropriate. Finally, the server-side watermark-training cost and the verification query cost per suspect model should scale efficiently with the number of clients.

\section{\textsc{LegoMark}}

\textbf{Overview of \textsc{LegoMark}.} \textsc{LegoMark} is designed to attain the four properties above simultaneously. Detailed algorithms are given in Appendix~\ref{app:algorithm}. We first describe the training protocol of \textsc{LegoMark}. The \textsc{LegoMark} server maintains a personalized adapter with a distinct watermark for each client in the FFT system. In what follows, we describe \textsc{LegoMark} under full client participation, where every client takes part in every round. \textsc{LegoMark} also applies to  partial client participation with only a change to the aggregation step; we evaluate this setting in Section~\ref{sec:exp_analysis}. In round $t$, client $i$ receives the latest adapter $\bm{\theta}_i^{t-1}$ from the server, attaches it to the frozen backbone $\bm{\phi}$, and performs $E$ local training epochs on $\mathcal{D}_i$, producing the locally updated adapter $\tilde{\bm{\theta}}_i^t$. Because different clients have to hold different watermarked adapters, directly averaging $\tilde{\bm{\theta}}_i^t$ would produce a single common adapter and fuse the distinct watermarks, impairing traceability (\emph{cf.} ablation results in Section~\ref{sec:exp_analysis}). The \textsc{LegoMark} server therefore aggregates the local adapters using \emph{task arithmetic}~\citep{taskarithmetic,rodriguez2026blackcatt}. Specifically, it computes the task vector of client $i$ as $\bm{\tau}_i^t = \tilde{\bm{\theta}}_i^t - \bm{\theta}_i^{t-1}$, and aggregates the task vectors as $\bar{\bm{\tau}}^t = \sum_{i=1}^{n} p_i \bm{\tau}_i^t$. The aggregated task vector $\bar{\bm{\tau}}^t$ is then applied to each client's own previous-round adapter, constructing the aggregated model: $\hat{\bm{\theta}}_i^t = \bm{\theta}_i^{t-1} + \bar{\bm{\tau}}^t$. In this way, every client receives the shared main-task knowledge while retaining its own client-specific parameter offset. Appendix~\ref{app:contamination} analyzes whether this aggregation can transfer watermark information across clients. With $\{\hat{\bm{\theta}}_1^t, \dots, \hat{\bm{\theta}}_n^t\}$, the server then performs the watermarking process to produce the watermarked adapters $\{\bm{\theta}_1^{t}, \dots, \bm{\theta}_n^{t}\}$, as detailed below.

\subsection{Binary Message-Encoded Watermarks}
\label{sec:binary_encoded_message}

We first present the design of \textsc{LegoMark} under a general binary codebook: binary message encoding, composable watermark bases, and composition-aware refinement. The first two reduce both $C_{\text{inj}}$ and $C_{\text{ver}}$ to $b = \Theta(\log n)$, while the third keeps the composed watermarks effective. Section~\ref{sec:hamming_coding} then replaces the codebook with a constant-weight structure that additionally rules out misattribution.

Before FFT begins, the server constructs a codebook $\mathcal{C}$ by encoding each client $i$'s identity as a distinct message $\mathbf{m}_i
=
(m_{i,1},\ldots,m_{i,b})
\in
\{\mathtt{0},\mathtt{1}\}^b$ with Hamming weight $h(\mathbf{m}_i)>0$, excluding the all-zero message. Encoding $n$ clients therefore requires $2^b-1\geq n$, giving a message length of $b=\left\lceil\log_2(n+1)\right\rceil$. Thus $b=\Theta(\log n)$.
The server then prepares $b$ secret base watermark datasets, $\mathcal{D}^{\text{base}} = \{\mathcal{D}^{\text{base}}_1,\ldots, \mathcal{D}^{\text{base}}_b\}$, one per bit position. The support $\mathcal{I}_{\mathtt{1}}(\mathbf{m}_i) = \{k\in[b]\mid m_{i,k}=\mathtt{1}\}$ then specifies which of these datasets client $i$'s adapter should respond to. For example, if $\mathbf{m}_i=\mathtt{1100}$, the watermarked adapter should produce the expected secret responses for triggers from $\mathcal{D}^{\text{base}}_1$ and $\mathcal{D}^{\text{base}}_2$, while behaving normally on triggers from $\mathcal{D}^{\text{base}}_3$ and $\mathcal{D}^{\text{base}}_4$.

A direct way to inject such watermarks, which we refer to as BEMark, is to train each client's adapter on its composite watermark dataset $\mathcal{D}^{\text{wm}}_i = \bigcup_{k\in\mathcal{I}_{\mathtt{1}}(\mathbf{m}_i)} \mathcal{D}^{\text{base}}_k$. Verification then requires only testing $C_{\text{ver}} = b = \Theta(\log n)$ triggers to decode the message. Injection, however, still runs a separate procedure for every client, leaving $C_{\text{inj}} = n$ unchanged.

\textbf{Constructing Watermarks via Watermark Bases.} Instead of training a separate watermark for every client, we associate each bit position $k$ with a reusable watermark base $\Delta_k^t$, a parameter update that induces the expected responses on the triggers of $\mathcal{D}^{\text{base}}_k$. Writing $w_i=h(\mathbf{m}_i)$ for the Hamming weight of client $i$'s message, its watermarked adapter is constructed as $\bm{\theta}_i^t = \hat{\bm{\theta}}_i^t + \frac{1}{w_i} \sum_{k\in\mathcal{I}_{\mathtt{1}}(\mathbf{m}_i)} \Delta_k^t$. The factor $1/w_i$ normalizes the composition by the number of selected bases to control the scale of the injected update. For example, when $\mathbf{m}_i=\mathtt{1100}$, we have $\bm{\theta}_i^t = \hat{\bm{\theta}}_i^t + \frac{1}{2}(\Delta_1^t+\Delta_2^t)$. Only $\Theta(\log n)$ bases are ever learned, giving $C_{\text{inj}} = \Theta(\log n)$, and once they are available, watermarking an adapter reduces to summing the bases selected by its message.

\setlength{\intextsep}{0mm}%
\begin{wrapfigure}{R}{0.4\textwidth}
    \centering
    \includegraphics[width=\linewidth]{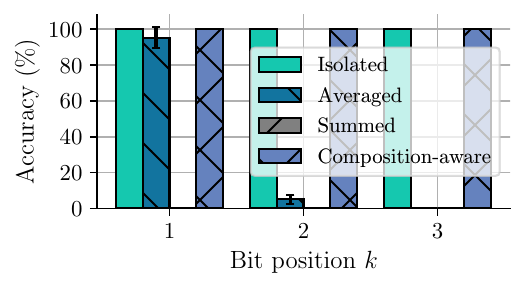}
    \vspace{-23pt}
    \caption{Independently trained bases achieve perfect accuracy in isolation,
but neither direct summation nor averaging preserves all three
watermarks. Composition-aware refinement restores their effectiveness.}
    \label{fig:motivation}
\end{wrapfigure}

To produce these watermark bases, an intuitive way is to construct a temporary
anchor adapter $\bm{\theta}_{\Delta}^t
=
\sum_{i=1}^{n}p_i\hat{\bm{\theta}}_i^t.$
Starting from this anchor, the server independently trains one adapter on
each base watermark dataset $\mathcal{D}^{\text{base}}_k$ for
$E^{\text{wm}}$ epochs, producing
$\{\bm{\theta}_{\Delta,1}^t,\ldots,
\bm{\theta}_{\Delta,b}^t\}$. The corresponding watermark base is $\Delta_k^t
=
\bm{\theta}_{\Delta,k}^t-\bm{\theta}_{\Delta}^t.$ 
Although each watermark base is effective in isolation in this way, its effectiveness degrades sharply once it is combined with others, since the mapping from parameters to model behavior is nonlinear. We illustrate this with an all-ones message of length $b=3$. As shown in Figure~\ref{fig:motivation}, each independently trained base achieves $100\%$ accuracy on its corresponding base dataset, whereas averaging the three bases yields accuracies of $95.33\%$, $5.00\%$, and $0\%$ on the respective datasets. We also evaluate direct summation, which yields $0\%$ accuracy on all three datasets. Neither operation preserves all three watermark behaviors, showing that standalone effectiveness does not ensure successful composition. This motivates the composition-aware refinement described next.

\begin{wrapfigure}{r}{0.53\textwidth}
\begin{minipage}{\linewidth}
\begin{algorithm}[H]
\footnotesize
\SetAlFnt{\footnotesize}
\SetAlCapFnt{\footnotesize}
\SetAlCapNameFnt{\footnotesize}
\caption{Composition-Aware Refinement}
\label{alg:composition_refinement}
\SetKwInOut{Input}{Input}
\SetKwInOut{Output}{Output}
\DontPrintSemicolon

\Input{adapters $\{\hat{\bm{\theta}}_i^t\}_{i\in[n]}$;
bootstrap bases $\{\Delta_k^{+,t}\}_{k\in[b]}$;
codebook $\{\mathbf{m}_i\}_{i\in[n]}$;
client sets $\{\mathcal{A}_k\}_{k\in[b]}$;
refinement steps $M$; watermark learning rate $\eta^{\text{wm}}$; base watermark datasets $\{\mathcal{D}^{\text{base}}_k\}_{k\in[b]}$ 
}
\Output{refined bases}

$\mathcal{K}\leftarrow
\{k\in[b]\mid\mathcal{A}_k\neq\varnothing\}$\; \label{algline:skip_non_used_k}


\For{$s=1,\ldots,M$}{
    Select the next $k\in\mathcal{K}$ in cyclic order\; \label{algline:select_k}
    
    Sample a mini-batch $\mathcal{B}_k$
    from $\mathcal{D}^{\text{base}}_k$\; \label{algline:select_minibatch}

    Uniformly sample an $i$ from $\mathcal{A}_k$\; \label{algline:select_i}
    
            $\bm{\theta}^{\text{cmp}}_{i,k}
            \leftarrow
            \hat{\bm{\theta}}_i^t
            + \frac{1}{w_i}(
        \Delta^{+,t}_k
        +
        \sum_{j\in\mathcal{I}_{\mathtt{1}}(\mathbf{m}_i)\setminus\{k\}}
        \Delta^{+,t}_j
    )$\; \label{algline:compostion_view_construction}
            
            $\mathcal{L}^{\text{ref}}_k
            \leftarrow
            \dfrac{1}{|\mathcal{B}_{k}|}
            \displaystyle\sum_{z\in\mathcal{B}_{k}}
            \ell(\bm{\theta}^{\text{cmp}}_{i,k};\bm{\phi},z)$\; \label{algline:loss_calculation}

            $\Delta_k^{+,t}
            \leftarrow
            \Delta_k^{+,t}
            -\eta^{\text{wm}}
            \nabla_{\Delta_k^{+,t}}
            \mathcal{L}^{\text{ref}}_k$\; \label{algline:gradient_cal_and_step}
}

\Return $\{\Delta_k^{+,t}\}_{k\in\mathcal{K}}$\;
\end{algorithm}
\end{minipage}
\vspace{-5pt}
\end{wrapfigure}

\textbf{Composition-Aware Refinement.}
We refer to the preceding training stage as
\emph{bootstrap learning} and denote the resulting bases by
$\{\Delta^{+,t}_k\}_{k\in[b]}$. We then add a \textit{composition-aware refinement} stage (Algorithm~\ref{alg:composition_refinement}): instead of optimizing a base in isolation, the server optimizes it inside a composed adapter that already contains the other bases selected by a real client message. Each base is thus trained under the same interference it must survive after composition.

Specifically, for each bit position $k$, the server uses the codebook to determine the set of clients whose messages contain that bit: $\mathcal{A}_k
=
\left\{
i\in[n]\mid k\in\mathcal{I}_{\mathtt{1}}(\mathbf{m}_i)
\right\}.$
If $\mathcal{A}_k=\varnothing$, bit $k$ is not active in any client's message, and
both its bootstrap learning and refinement are skipped (Line~\ref{algline:skip_non_used_k}). The server then refines each base through alternating optimization with a total of $M$ steps. At each refinement step $s$, it selects a bit position $k$ in cyclic order (Line~\ref{algline:select_k}), draws
a mini-batch $\mathcal{B}_k$ from $\mathcal{D}^{\text{base}}_k$ (Line~\ref{algline:select_minibatch}), and
uniformly samples a client $i\in\mathcal{A}_k$ (Line~\ref{algline:select_i}). It then constructs the composed model as $\bm{\theta}^{\text{cmp}}_{i,k}
    =
    \hat{\bm{\theta}}_i^t
    +
    \frac{1}{w_i}
    (
        \Delta^{+,t}_k
        +
        \sum_{j\in\mathcal{I}_{\mathtt{1}}(\mathbf{m}_i)\setminus\{k\}}
        \Delta^{+,t}_j
    )$ (Line~\ref{algline:compostion_view_construction}).
This model simulates the complete composition of bases used by client $i$ with $\mathbf{m}_i$.
The refinement loss then is
$\mathcal{L}^{\text{ref}}_k
    =
    \frac{1}{|\mathcal{B}_k|}
    \sum_{z\in\mathcal{B}_k}
    \ell(
        \bm{\theta}^{\text{cmp}}_{i,k};
        \bm{\phi},z
    )$ (Line~\ref{algline:loss_calculation}). 
In this step, the server updates only the selected base: $\Delta^{+,t}_k
    \leftarrow
    \Delta^{+,t}_k- \eta^{\text{wm}}
    \nabla_{\Delta^{+,t}_k}
    \mathcal{L}^{\text{ref}}_k,$
while all $\Delta^{+,t}_j$ with $j\neq k$ remain fixed (Line~\ref{algline:gradient_cal_and_step}). By cycling through the used bit positions, the server optimizes each selected base against the latest values of its composition partners.
After refinement, the server constructs the personalized watermarked adapter of client $i$ as $\bm{\theta}_i^t = \hat{\bm{\theta}}_i^t + \frac{1}{w_i} \sum_{k\in\mathcal{I}_{\mathtt{1}}(\mathbf{m}_i)} \Delta^{+,t}_k.$ As shown in Figure~\ref{fig:motivation}, averaging the three bases after composition-aware refinement preserves high accuracy on all three base datasets. A detailed complexity analysis of our method is given in Appendix~\ref{app:complexity}.

\subsection{Constant-Weight Coding for Reliable Tracing}
\label{sec:hamming_coding}

The unconstrained binary codebook used above does not guarantee protection against possible misattribution when bits are lost because of insufficient injection or post-processing, such as pruning. Consider $\mathcal{C}=\{\mathtt{1000},\mathtt{1100}\}$ and a decoded message $\mathbf{m}'=\mathtt{1000}$. This case admits two explanations: the suspect model genuinely carries message $\mathtt{1000}$, or it carries $\mathtt{1100}$ but its second bit has been decoded incorrectly as $\mathtt{0}$. In the latter case, the leaked adapter is attributed to the wrong client, and the error cannot be detected because $\mathbf{m}'$ is itself a valid message in $\mathcal{C}$. More generally, an unconstrained codebook may contain two messages such that one is a $\mathtt{1}\to\mathtt{0}$ error of the other. We address this weakness by jointly designing the codebook and verification rule so that such decoding errors can be detected rather than silently accepted as another client's identity.

\textbf{Approximate Z-Channel Behavior.} Our design is motivated by an empirical asymmetry in watermark decoding for generative language models. An active bit may be decoded as $\mathtt{0}$ when its watermark signal weakens, producing a $\mathtt{1}\to\mathtt{0}$ error. The reverse error is intrinsically harder: decoding an inactive bit as $\mathtt{1}$ requires the suspect model to reproduce the exact multi-token target response of that base dataset on a sufficient fraction of its triggered inputs, even though this trigger--response association is not intentionally embedded. In the settings examined in Section~\ref{sec:exp_analysis}, the target responses of active and inactive bits are separated by a wide margin in likelihood, and under the output-based verification rule no inactive bit is ever activated. These observations motivate a Z-channel~\citep{mackay2003information} approximation, which retains $\mathtt{1}\to\mathtt{0}$ errors while neglecting $\mathtt{0}\to\mathtt{1}$ errors. We use this approximation to design the constant-weight codebook and to establish its protection against active-bit losses. The resulting guarantee does not rule out false activations in general; Appendix~\ref{app:threshold} analyzes attribution reliability when such errors are possible, and Appendix~\ref{sec:discussion_on_Zchannel} discusses two scenarios that can violate the Z-channel model but fall outside our threat model.

\textbf{Constant-Weight Codebooks.}
Under the Z-channel model, \textsc{LegoMark} prepares all messages with the same weight, which prevents $\mathtt{1} \to \mathtt{0}$ errors from turning one client's message into another's.
For a message length $b$ and Hamming weight $w$, define the constant-weight message codebook
$\mathcal{C}_w^f
=
\left\{
\mathbf{m}\in\{\mathtt{0},\mathtt{1}\}^b
\mid h(\mathbf{m})=w
\right\}$.
This codebook contains $\binom{b}{w}$ messages, maximized by choosing
$w=\lceil b/2\rceil$. Accordingly, \textsc{LegoMark} selects the smallest
$b$ satisfying $\binom{b}{w}\geq n$. The server assigns clients $n$ distinct messages from this family, forming the codebook $\mathcal C_w\subseteq\mathcal C_w^f$. Under the Z-channel, this construction rules out misattribution as in Proposition~\ref{prop:detection}.

\begin{proposition}[Misattribution-Free Decoding]
\label{prop:detection}
Let $\mathbf{m}\in\mathcal{C}_w$  and let $\mathbf{m}'$ be the decoded message under the Z-channel model. Then: (\emph{i}) every nonempty error pattern yields
    $h(\mathbf{m}')<w$ and is detected by the weight check; and (\emph{ii}) $\mathbf{m}$ cannot be transformed into any other message in
    $\mathcal{C}_w$.

\vspace{-10pt}
\begin{proof}
    Each Z-channel error changes one active bit from $\mathtt{1}$ to
$\mathtt{0}$ and therefore strictly decreases the Hamming weight. This
immediately proves (\textit{i}). It also prevents a damaged message from
having weight $w$ and hence from matching another message in $\mathcal{C}_w$, proving (\textit{ii}). 
\end{proof}
\vspace{-10pt}
\end{proposition}


Thus, although the transition
$\mathtt{1100}\to\mathtt{1000}$ remains possible, the two messages cannot both belong to $\mathcal{C}_w$. The damaged message is therefore detected rather than misattributed. This guarantee comes at the cost of a slightly longer message. As shown in Appendix~\ref{app:overhead}, its additive message-length overhead is $\Theta(\log\log n)$ bits, while the total message length remains $b = \Theta(\log n)$. Consequently, the constant-weight constraint preserves the logarithmic scaling of the message length.

\textbf{Three-Outcome Verification.}
Built upon Proposition~\ref{prop:detection}, we design the three-outcome verification strategy. Given a suspect model, the verifier tests it using $b$ triggers from base watermark datasets, computes the per-bit accuracy, and interprets bit $k$ as
$\mathtt{1}$ if its accuracy is at least the verification threshold $\nu$
and $\mathtt{0}$ otherwise, yielding the recovered message
$\mathbf{m}'$ with $w'=h(\mathbf{m}')$. The threshold $\nu$ trades successful attribution against false activation; Appendix~\ref{app:threshold} discusses its choice and states the conditions under which attribution remains reliable when inactive bits may be falsely activated.

The verification procedure then has the following three outcomes: 
(\textit{i}) \emph{Attribution}: if $\mathbf{m}'$ matches an assigned client message, the verifier attributes the suspect model to that client. Under the Z-channel, this outcome implies that no bit error has occurred. 
(\textit{ii}) \emph{Abstention}: if $\mathbf{m}'\neq\mathbf{0}$ but does not match any assigned message, the verifier observes evidence of watermarking but withholds client attribution. Under the Z-channel, this outcome includes every partially damaged message.
(\textit{iii}) \emph{No watermark detected}: if $\mathbf{m}'=\mathbf{0}$, the verifier detects no watermark signal.
Together, these outcomes enable safe degradation under the Z-channel model as verification shifts from correct attribution to abstention or non-detection without identifying an
incorrect client when bits are lost.

\section{Experiments}

\subsection{Experimental Settings}
\label{sec:exp_setting}

\textbf{FFT Settings.}
We evaluate \textsc{LegoMark} on three language datasets,
AG-News~\citep{zhang2015character}, DBPedia-$14$~\citep{lehmann2015dbpedia}, and
SNLI~\citep{snli}, and one vision-language dataset,
SLAKE~\citep{slake}. Additional experiments in
Appendix~\ref{app:more_downstream} and Appendix~\ref{app:open_ended} show that \textsc{LegoMark} remains effective on additional downstream tasks. We consider both independent and identically distributed (IID) data and non-IID data, partitioned using a Dirichlet distribution~\citep{minka2000estimating} with a concentration parameter
$0.5$. By default, we use Qwen$2$-$7$B~\citep{qwen2} for language tasks and
LLaVA-$1.5$-$7$B~\citep{llava15} for SLAKE. Experiments in
Appendix~\ref{app:additional_models} show that \textsc{LegoMark} remains effective across other popular backbones. We apply LoRA~\citep{LoRA} with rank $r=32$ to all query, key, and value projections in the language backbone. Unless
otherwise specified, we use $n=20$ clients and run FFT for $5$
rounds on the language datasets and $10$ rounds on SLAKE. We consider full client participation by default and present the results of FFT systems with different participation ratios in Section~\ref{sec:exp_analysis}. Detailed training settings are provided in Appendix~\ref{app:ft_settings}. All experiments are conducted on compute nodes of the Frontier supercomputer at Oak Ridge National Laboratory, each equipped with $4$ AMD MI$250$X accelerators exposing $8$ GPUs with $64$\,GB of memory each. All experiments are repeated with $3$ random seeds, and we report the mean and standard deviation, omitting the latter when it is zero.

\textbf{Baseline Settings.}
We compare \textsc{LegoMark} with two representative traceable watermarking
methods: FedTracker~\citep{shao2024fedtracker}, which requires white-box
verification, and TraMark~\citep{tramark}, which supports black-box
verification. We also include BEMark, an internal baseline introduced in
Section~\ref{sec:binary_encoded_message}. BEMark assigns each client a
binary message and directly trains its adapter on the union of the base
watermark datasets corresponding to its active bits. We use OpenAI Codex to generate synthetic watermark datasets consisting of
fictitious concepts as triggers and their associated triggered input-response pairs. Dataset construction and examples are provided in Appendix~\ref{app:exp_watermark_dataset}. Each watermark dataset contains $100$ pairs, and watermarking uses $\eta^{\text{wm}}=10^{-4}$ with $E^{\text{wm}}=5$ epochs. Under the default setting of $n=20$ clients, BEMark uses a message length of $b=5$, whereas the constant-weight codebook of \textsc{LegoMark} requires $b=6$ with $w=3$. Both methods use a verification threshold of $\nu=0.5$. For \textsc{LegoMark}, composition-aware refinement is given $M=1{,}500$ gradient steps, matching the total number of steps taken during bootstrap learning. We provide the sensitivity analysis on $E^{\text{wm}}$, $M$ and LoRA rank $r$ in Appendix~\ref{app:wm_epoch_and_lora_rank_and_refine_step}.

\textbf{Metrics.} We measure model utility using main-task accuracy (MTA), defined as the average accuracy of the $n$ personalized models. To evaluate traceability, we report the successful attribution rate (SAR), defined as the fraction of models attributed to their true source clients; the misattribution rate (MAR), the fraction attributed to incorrect clients; the abstention rate (AbR), the fraction for which the verifier observes watermark-like evidence but withholds client attribution; and the no-watermark rate (NWR), the fraction for which no watermark signal is detected. These four outcomes are mutually exclusive and exhaustive.

\begin{table*}[t]

  \centering

  \caption{Comprehensive results of MTA and SAR across four datasets of \textsc{LegoMark} and baselines.
  }

  \scalebox{0.82}{

    \begin{tabular}{lccccccccc}

    \toprule

    \multirow{2}[2]{*}{Method} & \multicolumn{2}{c}{AG-News} & \multicolumn{2}{c}{DBPedia-$14$} & \multicolumn{2}{c}{SNLI} & \multicolumn{2}{c}{SLAKE}  &

    Avg.\\

    \cmidrule(r){2-3} \cmidrule(r){4-5} \cmidrule(r){6-7} \cmidrule(r){8-9}

          & MTA   & SAR  & MTA   & SAR & MTA   & SAR & MTA   & SAR & MTA  \\

    \midrule

    \textit{IID} \\

    FedAvg & $92.26_{\pm 0.06}$ & $-$  & $99.07_{\pm 0.14}$ & $-$ & $92.65_{\pm 0.09}$ & $-$ & $74.12_{\pm 0.86}$ & $-$ & $89.53$ \\

    FedTracker  & $92.25_{\pm 0.07}$ &  $100.0$ & $99.08_{\pm 0.14}$ &  $100.0$ & $92.64_{\pm 0.09}$ & $100.0$ & $73.98_{\pm 0.55}$ & $100.0$ & $89.49$ \\

    TraMark & $92.09_{\pm 0.03}$ &  $100.0$ & $99.05_{\pm 0.12}$ &  $100.0$ & $92.46_{\pm 0.04}$ & $100.0$ & $70.87_{\pm 0.26}$ & $100.0$ & $88.62$ \\

    BEMark & $92.10_{\pm 0.06}$ &  $100.0$ & $99.07_{\pm 0.12}$ &  $100.0$ & $92.57_{\pm 0.03}$  & $100.0$ & $73.77_{\pm 0.46}$ & $100.0$ & $89.38$ \\

    \rowcolor[rgb]{.9,.9,.9}\textsc{LegoMark} & $91.99_{\pm 0.09}$ &  $100.0$ & $99.06_{\pm 0.10}$ &  $100.0$ & $92.54_{\pm 0.03}$ & $100.0$ & $74.10_{\pm 0.56}$ & $100.0$ & $89.42$ \\

    \midrule
    \midrule

    \textit{Non-IID} \\

    FedAvg & $87.94_{\pm 3.80}$  & $-$ & $98.92_{\pm 0.26}$ & $-$  & $90.87_{\pm 0.70}$ &  $-$ & $75.78_{\pm 1.42}$ & $-$ & $88.38$ \\

    FedTracker  & $88.20_{\pm 3.33}$ &  $100.0$ & $98.93_{\pm 0.25}$ &  $100.0$ & $90.82_{\pm 0.72}$ & $100.0$ & $75.57_{\pm 1.19}$ & $100.0$ & $88.38$ \\

    TraMark & $85.04_{\pm 2.27}$ &  $100.0$ & $98.78_{\pm 0.23}$ &  $100.0$ & $83.91_{\pm 4.13}$ & $100.0$ & $71.50_{\pm 0.20}$ & $100.0$ & $84.81$ \\

    BEMark & $86.13_{\pm 5.08}$ &  $100.0$ & $98.95_{\pm 0.18}$ &  $100.0$ & $91.37_{\pm 0.43}$ & $100.0$ & $75.46_{\pm 0.43}$ & $100.0$ & $87.98$ \\

    \rowcolor[rgb]{.9,.9,.9}\textsc{LegoMark} & $87.72_{\pm 3.14}$ &  $100.0$ & $98.93_{\pm 0.17}$ &  $100.0$ & $91.32_{\pm 0.66}$ & $100.0$  & $75.18_{\pm 0.47}$ & $100.0$ & $88.29$ \\

    \bottomrule

    \end{tabular}%

    }

  \label{tab:main_result}%

\end{table*}%

\subsection{Main Results}
\label{sec:main_results}

\begin{wrapfigure}{r}{0.45\textwidth}
    \centering
    \includegraphics[width=\linewidth]{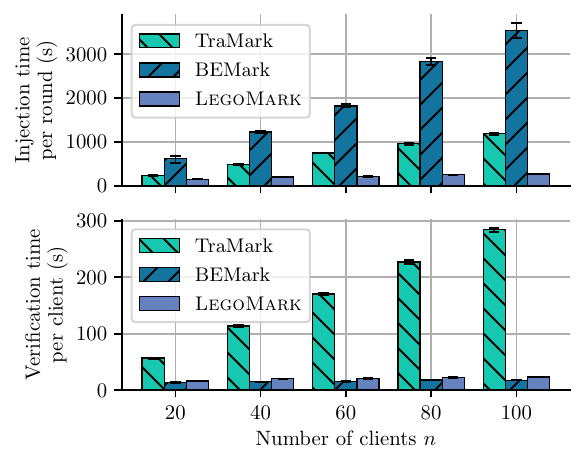}
    \vspace{-15pt}
    \caption{Total server-side watermark injection time per
    round (top) and verification time per suspect client (bottom).}
    \label{fig:cost_scale}
\end{wrapfigure}

\begin{wrapfigure}{r}{0.45\textwidth}
    \centering
    \includegraphics[width=\linewidth]{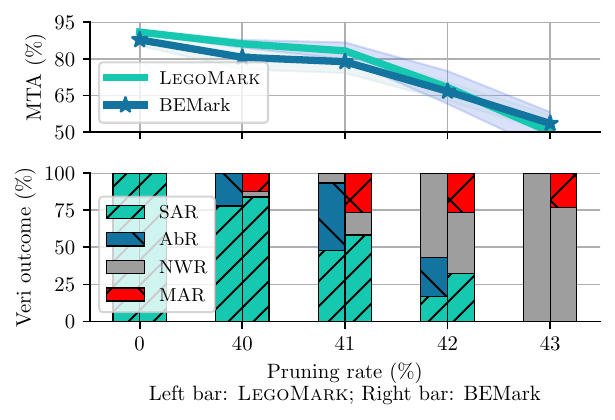}
    \vspace{-20pt}
    \caption{Behavior under pruning: MTA (top) and the verification outcomes (bottom).}
    \label{fig:misattribution}
\end{wrapfigure}

We evaluate \textsc{LegoMark} against the four properties defined in
Section~\ref{sec:system}: fidelity and traceability in
Table~\ref{tab:main_result}, efficiency in Figure~\ref{fig:cost_scale}, and
attribution reliability under post-processing in
Figure~\ref{fig:misattribution}.

\textbf{Fidelity and Traceability.} Table~\ref{tab:main_result} examines how much main-task utility each method sacrifices to achieve traceability, across four datasets under IID and non-IID data distributions. All methods, including \textsc{LegoMark}, achieve $100\%$ SAR, so full traceability serves as a common prerequisite rather than a point of comparison. The methods differ in the fidelity cost of reaching it. \textsc{LegoMark}'s average MTA is only $0.11$ and $0.09$ percentage points below the watermark-free FedAvg baseline under IID and non-IID data. In contrast, TraMark reduces the average MTA by $3.57$ percentage points under non-IID data, whereas \textsc{LegoMark} retains accuracy comparable to the white-box baseline FedTracker while requiring only black-box access for verification.

\setlength{\intextsep}{0mm}%

\textbf{Injection and Verification Efficiency.}
Figure~\ref{fig:cost_scale} reports the wall-clock time of the server-side injection per communication round and the verification per suspect adapter as the client population increases.
When the number of clients grows from $20$ to $100$, \textsc{LegoMark}'s injection time increases from $150$ to $269$~s, compared with $232$ to $1,185$~s for TraMark and $615$ to $3,536$~s for BEMark.
At $100$ clients, \textsc{LegoMark} achieves injection speedups of $4.4\times$ over TraMark and $13.1\times$ over BEMark, demonstrating the benefit of sharing watermark optimization across clients.
Verification is also efficient: \textsc{LegoMark} takes approximately $23$~s per suspect adapter, compared with $284$~s for TraMark when $n=100$, yielding a $12.3\times$ speedup.
BEMark takes approximately $18$~s because it uses shorter messages, with $7$ bits compared with \textsc{LegoMark}'s $9$.
Additionally, across all evaluated client populations, \textsc{LegoMark} maintains stable MTA and near-perfect SAR, indicating that its efficiency gains do not compromise utility or attribution performance (\emph{cf.} Appendix~\ref{app:scalability_results}).
Its modest additional verification time relative to BEMark is consistent with the longer messages required by the constant-weight construction.

\setlength{\intextsep}{0mm}%

\textbf{Attribution Reliability through Safe Degradation.}
Figure~\ref{fig:misattribution} evaluates how BEMark and \textsc{LegoMark} respond when leaked adapters undergo increasingly aggressive magnitude pruning on SNLI. The two methods exhibit similar MTA degradation, but their attribution outcomes differ substantially.
Across all evaluated pruning rates and runs, \textsc{LegoMark} records zero misattribution: as watermark evidence weakens, unsuccessful attribution results in abstention or non-detection.
BEMark instead peaks at an MAR of $26.7\%$, and at the highest pruning rate, it still misattributes $23.3\%$ of adapters even though none are correctly attributed.
\textsc{LegoMark}'s observed behavior is consistent with Proposition~\ref{prop:detection}: when decoding errors only remove active bits, a damaged constant-weight message cannot match another client's message.
These results demonstrate safe degradation under the evaluated pruning settings, with reduced attribution availability accompanied by abstention or non-detection rather than misattribution. We compare \textsc{LegoMark} with another black-box method TraMark with results reported in Appendix~\ref{app:tramark_pruning} since latter's MTA collapses well before the pruning rates at which \textsc{LegoMark} still functions. Additional results in Appendix~\ref{app:additional_postprocessing} cover quantization, further fine-tuning, and two stronger removal attacks; none of them causes misattribution.

\subsection{More Analysis}
\label{sec:exp_analysis}

\setlength{\intextsep}{0mm}%
\begin{wrapfigure}{r}{0.4\textwidth}
    \centering
    \includegraphics[width=\linewidth]{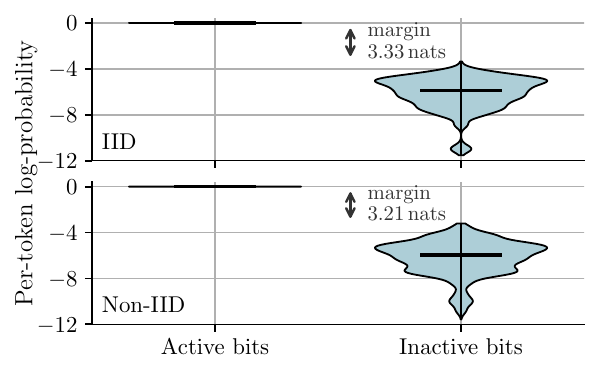}
    \vspace{-20pt}
    \caption{Distributions of the per-token log-probability
    for active and inactive bits on SNLI.}
    \label{fig:zchannel_verification}
\end{wrapfigure}

\textbf{Empirical Support for the Z-Channel Model.}
We examine a key premise underlying the Z-channel approximation
in Section~\ref{sec:hamming_coding}.
Figure~\ref{fig:zchannel_verification} compares the distributions of mean per-token log-probabilities assigned to the target responses for active and inactive bits.
Active bits receive high likelihoods, with median log-probabilities near zero, whereas inactive bits have substantially lower medians of $-5.89$ under IID data and $-5.98$ under non-IID data. 
The minimum log-probability gaps are $3.33$ nats under IID data and $3.21$ nats under non-IID data.
More directly, applying the output-based verification rule with $\nu=0.5$ yields no observed $\mathtt{0}\to\mathtt{1}$ decoding errors in either setting. This behavior also holds across all evaluated post-processing methods, including pruning, quantization, and further fine-tuning: none of the inputs associated with inactive bits produces its expected target response. 
Thus, the empirical watermark accuracy of every inactive bit is exactly zero, rather than merely below the verification threshold. Likewise, across $180{,}000$ trigger queries to unwatermarked adapters, no target response is produced and no bit is activated at any threshold (\textit{cf.} Appendix~\ref{app:threshold}). These observations support the Z-channel approximation and indicate that unrelated models are not falsely attributed.

\setlength{\intextsep}{0mm}%
\begin{wrapfigure}{r}{0.43\textwidth}
    \centering
    \includegraphics[width=\linewidth]{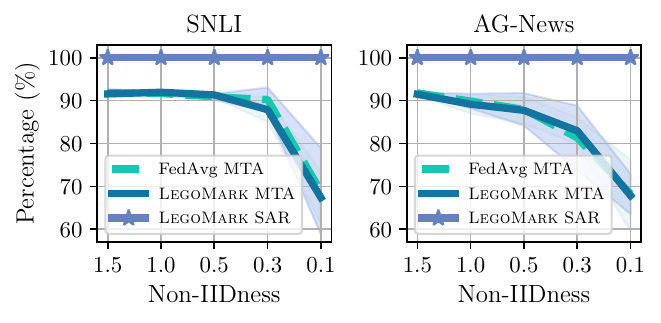}
    \vspace{-15pt}
    \caption{Effect of non-IIDness on \textsc{LegoMark} and FedAvg.}
    \label{fig:noniidness}
\end{wrapfigure}
\textbf{Data Heterogeneity.} We vary the Dirichlet concentration parameter from $1.5$ to $0.1$, spanning less heterogeneous to highly skewed client data, and compare \textsc{LegoMark} against watermark-free FedAvg on SNLI and AG-News. Figure~\ref{fig:noniidness} shows two effects. First, heterogeneity degrades the main task itself: MTA drops from above $90\%$ to below $70\%$ as the parameter decreases to $0.1$, on both datasets and for both methods. The similar decline suggests that the utility loss is primarily associated with data heterogeneity. Second, tracing is unaffected: SAR stays at $100\%$ at every heterogeneity level. These results suggest that server-side watermark learning remains effective across the evaluated client-data distributions.

\begin{wraptable}{r}{0.50\textwidth}
\vspace{-1.0em}
  \centering
\caption{MTA ($\%$) of FedAvg and \textsc{LegoMark} under partial participation with $n=100$ clients on SNLI for $T=10$ rounds. Complete results with standard deviations are given in Appendix~\ref{app:client_sampling}.}
  \label{tab:client_sampling}
  \scalebox{0.8}{
    \begin{tabular}{lcccc}
    \toprule
    \revise{Method} & \revise{$\rho=0.1$} & \revise{$\rho=0.2$} & \revise{$\rho=0.3$} & \revise{$\rho=0.4$} \\
    \midrule
    \revise{\textit{IID}} \\    
    \revise{FedAvg} & \revise{$92.46$} & \revise{$92.47$} & \revise{$92.47$} & \revise{$92.44$} \\
    \rowcolor[rgb]{.9,.9,.9}\revise{\textsc{LegoMark}} & \revise{$92.24$} & \revise{$92.30$} & \revise{$92.32$} & \revise{$92.31$} \\
    \midrule
    \midrule
    \revise{\textit{Non-IID}} \\
    \revise{FedAvg} & \revise{$90.75$} & \revise{$89.92$} & \revise{$91.06$} & \revise{$91.12$} \\
    \rowcolor[rgb]{.9,.9,.9}\revise{\textsc{LegoMark}} & \revise{$90.41$} & \revise{$90.47$} & \revise{$91.26$} & \revise{$91.40$} \\
    \bottomrule
    \vspace{1pt}
    \end{tabular}%
  }
\end{wraptable}
\textbf{Partial Client Participation.}
Our default setting considers full participation, but \textsc{LegoMark} also works with partial participation in an FFT system. In each round, only the sampled clients train locally, and their aggregated task vector is applied to every client's adapter. Watermark learning runs entirely on the server over the codebook of all clients and therefore does not depend on which clients participate. We evaluate this setting with $n=100$ clients on SNLI for $T=10$ rounds and vary the participation rate $\rho$ from $0.1$ to $0.4$. After training, every client receives its adapter, and attribution is evaluated on all $100$ clients. As shown in Table~\ref{tab:client_sampling}, \textsc{LegoMark} preserves fidelity under partial participation: its MTA stays within $0.55$ points of FedAvg in every setting, under both IID and non-IID data. Traceability is also unaffected: \textsc{LegoMark} achieves $100\%$ SAR with no abstention, misattribution, or non-detection at every sampling rate. This includes clients that are never sampled during training, which occur with probability $(1-\rho)^{T} \approx 35\%$ for each client at $\rho=0.1$. These results show that \textsc{LegoMark} remains effective when only a small fraction of clients participates in each round.

\begin{wraptable}{r}{0.51\textwidth}
\vspace{-0.9em}
\centering
\caption{\revise{Server-side storage and total adapter construction time per round of \textsc{LegoMark} on IID SNLI.}}
\label{tab:compact_storage}
\scalebox{0.8}{
\begin{tabular}{cccccc}
\toprule
& & \multicolumn{2}{c}{\revise{Storage (MiB)}} & & \\
\cmidrule(lr){3-4}
\revise{$n$} & \revise{$b$} & \revise{Per-client} & \revise{\textsc{LegoMark}} & \revise{Constr. (s)} & \revise{MTA} \\
\midrule
\revise{$20$} & \revise{$6$} & \revise{$525.00$}     & \revise{$183.75\ (2.9\times)$} & \revise{$0.61$} & \revise{$92.54$} \\
\revise{$40$} & \revise{$8$} & \revise{$1{,}050.00$} & \revise{$236.25\ (4.4\times)$} & \revise{$1.26$} & \revise{$92.44$} \\
\revise{$60$} & \revise{$8$} & \revise{$1{,}575.00$} & \revise{$236.25\ (6.7\times)$} & \revise{$1.89$} & \revise{$92.29$} \\
\revise{$80$} & \revise{$9$} & \revise{$2{,}100.00$} & \revise{$262.50\ (8.0\times)$} & \revise{$2.85$} & \revise{$92.20$} \\
\bottomrule
\end{tabular}}
\end{wraptable}
\revise{\textbf{Server Storage and Adapter Construction Cost.}
Beyond injection and verification, the server must also store and construct a personalized adapter for every client. A direct implementation would keep $n$ separate adapters, so storage grows linearly with the number of clients. \textsc{LegoMark} avoids this cost. In every round, all clients receive the same main-task update, and each client additionally receives the watermark bases selected by its fixed message. Hence, every client's adapter consists of two parts: a shared component that accumulates the main-task updates and is identical for all clients, and the sum of the watermark bases its message selects, each accumulated over rounds. The server therefore only needs to store the shared component and $b$ accumulated bases, that is, $b+1$ adapters instead of $n$. Whenever a client's adapter is needed, the server builds it by adding the selected bases to the shared component, which takes only a few tensor additions and no training (\textit{cf.} Appendix~\ref{app:compact_storage} for more details). As shown in Table~\ref{tab:compact_storage}, \textsc{LegoMark}'s storage grows only with $b$, reducing storage by $2.9\times$ at $n=20$ and $8.0\times$ at $n=80$, with the gap widening as $n$ grows. Constructing an adapter takes about $0.03$\,s per client, which is negligible within a communication round. Meanwhile, MTA remains stable and SAR stays at $100\%$ as $n$ increases.}

\begin{wraptable}{r}{0.57\textwidth}
\vspace{-0.8em}
  \centering
\caption{Ablation study of \textsc{ta}, \textsc{bs}, and \textsc{car} under non-IID settings. \revise{Results are averaged over SNLI, DBPedia-$14$, and AG-News.} Complete results with standard deviations are given in Appendix~\ref{app:full_ablation_results}.}
  \label{tab:ablation}
  \scalebox{0.8}{
    \begin{tabular}{lcccccc}
    \toprule
    Method & MTA & SAR & MAR & AbR & NWR & FAR \\
    \midrule
    w/o \textsc{ta} & \revise{$88.61$} & \revise{$3.89$} & \revise{$0.00$} & \revise{$96.11$} & \revise{$0.00$} & \revise{$63.52$} \\
    w/o \textsc{car}    & \revise{$91.99$} & \revise{$5.00$} & \revise{$0.00$} & \revise{$94.44$} & \revise{$0.56$} & \revise{$0.00$} \\
    w/o \textsc{bs}     & \revise{$92.24$} & \revise{$95.56$} & \revise{$0.00$} & \revise{$4.44$} & \revise{$0.00$} & \revise{$0.00$} \\
    \rowcolor[rgb]{.9,.9,.9}\textsc{LegoMark} & \revise{$92.66$} & \revise{$100.00$} & \revise{$0.00$} & \revise{$0.00$} & \revise{$0.00$} & \revise{$0.00$} \\
    \bottomrule
    \vspace{1pt}
    \end{tabular}%
  }
\end{wraptable}
\textbf{Ablation Study.} Table~\ref{tab:ablation} isolates task-arithmetic (\textsc{ta}) aggregation, bootstrap learning (\textsc{bs}), and composition-aware refinement (\textsc{car}), and additionally reports the false activation rate (FAR): the percentage of inactive bit positions decoded as active. Replacing \textsc{ta} with FedAvg averages the personalized adapters into a single global one, so every adapter retains traces of bases that its own message does not select: FAR reaches \revise{$63.52\%$}, and SAR collapses to \revise{$3.89\%$}. The recovered messages then carry too many active bits to match any assigned one, so the weight check yields abstentions and MAR stays at \revise{$0.00\%$} despite this severe violation of the Z-channel model; this is the only evaluated setting in which we observe false activation within our threat model. Composing the bootstrap bases without \textsc{car} leaves SAR at $5.00\%$, consistent with the interference in Figure~\ref{fig:motivation}, whereas \textsc{car} without \textsc{bs} reaches \revise{$95.56\%$}: refinement is most effective when each base carries its own watermark signal. \revise{Combining both achieves $100\%$ SAR with no false activation and the highest MTA.}

\revise{\textbf{Additional Results.}
We further show that \emph{(i)} the efficiency gain of \textsc{LegoMark} stems from sharing watermark bases rather than from the codebook in Appendix~\ref{app:bewmark_cwc}; \emph{(ii)} \textsc{LegoMark} extends to open-ended generation tasks on GSM$8$K~\citep{gsm8k} and Dolly-$15$K~\citep{dolly} in Appendix~\ref{app:open_ended}; \emph{(iii)} per-round injection makes the adapters held during training traceable in Appendix~\ref{app:per_round}; and \emph{(iv)} verification tolerates a tenfold smaller query budget with little loss in attribution in Appendix~\ref{app:additional_postprocessing}. We also examine \emph{(v)} how \textsc{LegoMark} behaves under collusion, which lies outside our threat model in Appendix~\ref{app:collusion}.}

\section{Conclusion} \textsc{LegoMark} is an efficient and traceable black-box watermarking method for FFT. Its compositional design builds client-specific watermarks from $\Theta(\log n)$ shared watermark bases, and composition-aware refinement keeps each base effective after combining them. Constant-weight coding turns decoded damaged messages into abstention or non-detection rather than misattribution under approximated Z-channel. Experiments show high attribution rates with minimal main-task cost and no misattribution under the evaluated post-processing attacks. At $n=100$, injection and verification are $4.4\times$ and $12.3\times$ faster than TraMark. We discuss limitations and future work in Appendix~\ref{app:limitation_futurework}.

\clearpage

\subsection*{AI use statement}

We used OpenAI Codex to generate the synthetic watermark datasets. We also used AI tools to provide feedback on proposed propositions and their proofs, as well as our methodology design. Additionally, we used generative AI tools to revise manuscript text (e.g., grammar checking and term choice), improving its organization and readability, and revising plotting code. We reviewed the AI-assisted content for correctness and consistency with our methods and experimental results. For the generated watermark datasets, we verified that different datasets use distinct triggers and target responses. We take responsibility for the final content of this work, including all text, claims, code, and datasets produced with the assistance of generative AI.




\subsection*{Ethics statement}

\textsc{LegoMark} aims to support accountability for unauthorized redistribution of federated fine-tuned adapters. Incorrect attribution could harm innocent clients, motivating our design to withhold attribution when watermark evidence is insufficient. However, the protection against misattribution depends on the stated assumptions, and watermark evidence alone does not establish who performed or authorized a redistribution. Attribution results should therefore be assessed alongside other evidence before consequential action is taken. Our watermark datasets use fictional entities and synthetic trigger--response pairs. In deployment, secret watermark materials should be protected against disclosure, which could enable forgery and undermine attribution reliability.



\subsection*{Reproducibility statement}

We detail the hyperparameter settings and hardware configuration in
Section~\ref{sec:exp_setting} and Appendix~\ref{app:ft_settings}.
Upon publication of this manuscript, we will publicly release the
source code and synthetic watermark datasets used in our experiments
to facilitate reproduction of the reported results.




\subsubsection*{Acknowledgments}
This research used resources of the Oak Ridge Leadership Computing Facility at the Oak Ridge National Laboratory, which is supported by the Advanced Scientific Computing Research programs in the Office of Science of the U.S. Department of Energy under Contract No. DE-AC05-00OR22725. The United States Government retains and the publisher, by accepting the article for publication, acknowledges that the United States Government retains a non-exclusive, paid-up, irrevocable, world-wide license to publish or reproduce the published form of this manuscript, or allow others to do so, for United States Government purposes. The Department of Energy will provide public access to these results of federally sponsored research in accordance with the DOE Public Access Plan (http://energy.gov/downloads/doe-public-access-plan).

\bibliography{iclr2027_conference}
\bibliographystyle{iclr2027_conference}

\clearpage

\appendix
\section{Appendix}

\subsection{Notation Table}

\begin{table}[t]
    \centering
    \caption{Notation table.}
    \label{tab:notation}
    \renewcommand{\arraystretch}{1.15}
    \scalebox{0.77}{
    \begin{tabular}{ll}
        \toprule
        \textbf{Symbol} & \textbf{Description} \\
        \midrule

$\mathcal{W}$ & Set of target modules adapted with LoRA. \\
$W$ & Frozen weight matrix of a target module. \\
$W'$ & Effective weight matrix, $W'=W+B_WA_W$. \\
$A_W,B_W$ & Trainable low-rank matrices associated with $W$. \\

        \midrule

$\bm{\theta}$ & Collection of trainable LoRA parameters. \\
$\bm{\theta}^t$ & Shared adapter after aggregation in round $t$ under standard FFT. \\
$\bm{\theta}_i$ & Personalized watermarked adapter of client $i$. \\
$\bm{\theta}_i^t$ & Watermarked adapter of client $i$ at the end of round $t$. \\
$\tilde{\bm{\theta}}_i^t$ & Adapter of client $i$ after local training in round $t$. \\
$\hat{\bm{\theta}}_i^t$ & Adapter of client $i$ after task-arithmetic aggregation, before injection. \\
$\bm{\theta}_{\Delta}^t$ & Common anchor adapter used for bootstrap learning in round $t$. \\
$\bm{\theta}_{\Delta,k}^t$ & Anchor adapter after bootstrap training on $\mathcal{D}^{\text{base}}_k$. \\
$\bm{\theta}^{\text{cmp}}_{i,k}$ & Composed adapter of client $i$ used to refine watermark base $k$. \\

        \midrule

$\bm{\tau}_i^t$ & Local task vector, $\bm{\tau}_i^t=\tilde{\bm{\theta}}_i^t-\bm{\theta}_i^{t-1}$. \\
$\bar{\bm{\tau}}^t$ & Aggregated task vector, $\bar{\bm{\tau}}^t=\sum_i p_i\bm{\tau}_i^t$. \\
$\Delta_k^t$ & Watermark base for bit position $k$ in round $t$. \\
$\Delta_k^{+,t}$ & Watermark base initialized by bootstrap learning and updated during composition-aware refinement. \\

        \midrule

$\mathcal{D}_i$ & Private main-task dataset of client $i$. \\
$\mathcal{D}^{\text{wm}}_i$ & Composite watermark dataset assigned to client $i$. \\
$\mathcal{D}^{\text{base}}$ & Collection of secret base watermark datasets. \\
$\mathcal{D}^{\text{base}}_k$ & Base watermark dataset associated with bit position $k$. \\

        \midrule

$\mathcal{L}$ & Global main-task loss. \\
$\mathcal{L}_i$ & Local main-task loss of client $i$. \\
$\mathcal{L}^{\text{wm}}_i$ & Watermark loss on client $i$'s assigned dataset. \\
$\mathcal{L}^{\text{ref}}_k$ & Mini-batch watermark loss used to refine watermark base $k$. \\

        \midrule

$\mathcal{C}$ & Codebook of messages assigned to clients. \\
$\mathcal{C}_w^f$ & Family of all length-$b$ binary messages with Hamming weight $w$. \\
$\mathcal{C}_w$ & Length-$b$ binary messages with Hamming weight $w$ with $|\mathcal{C}_w| = n$. \\
$\mathbf{m}_i$ & Binary message assigned to client $i$. \\
$m_{i,k}$ & Bit at position $k$ in client $i$'s message. \\
$\mathbf{m}'$ & Binary message recovered from a suspect model. \\
$w_i$ & Weight of client $i$'s message, $w_i=h(\mathbf{m}_i)$. \\
$w$ & Common message weight in the constant-weight codebook. \\
$w'$ & Weight of the recovered message, $w'=h(\mathbf{m}')$. \\

        \midrule

$E$ & Number of local main-task training epochs per round. \\
$E^{\text{wm}}$ & Number of bootstrap training epochs per base watermark dataset. \\
        \bottomrule
    \end{tabular}    }
\end{table}
Table~\ref{tab:notation} groups related symbols and their definitions for easy reference.

\subsection{Related Works}
\label{app:related_works}

\textbf{Watermarks in FL and FFT.}
Intellectual property protection of federated models has recently attracted
attention, since such models are trained using contributions from all participating clients~\citep{lansari2023federated}. A malicious
client that redistributes its model without authorization harms the interests of every participant.
Model watermarking~\citep{uchida2017embedding} has emerged as an effective way
to mitigate this leakage risk. Existing watermarks fall into two categories,
white-box and black-box, depending on the access level required for
verification. White-box methods~\citep{uchida2017embedding, shao2024fedtracker, darvish2019deepsigns, liang2023fedcip, li2022watermarking, zhang2024fedmark, yu2023leaked,
li2022fedipr, xu2024robwe} typically inject watermarks into model parameters and thus
require full access to the parameters of the suspect model, which is
unavailable when a leaked model is exposed only through a query interface,
e.g., deployed as an API. Black-box
methods~\citep{waffle, li2023plmmark, chen2023fedright, nie2024persistverify, nie2024fedcrmw, wu2022cits, li2024revisiting, zhao2025nsmark,
rodriguez2026blackcatt} instead make the model learn secret trigger-response
pairs that serve as the watermark evidence, so that verification only requires
querying the suspect model.

\textbf{Traceable Watermarks.}
Traceability of watermarks has also been studied recently, requiring that a detected
watermark additionally identify which client leaked the
model~\citep{shao2024fedtracker, mfl-owner, embtracker, tramark}. A similar need arises outside the federated setting: Hot-Swap MarkBoard~\citep{hotswap} encodes a user-specific binary signature by embedding one watermark per bit in a separate branch of a multi-branch LoRA module, so users assemble per-user models by swapping branches rather than retraining. There, a model owner trains a model once and then hands a copy to each user, who only runs inference on it: the watermark is inserted at release time, and the model is never trained again. In FFT, the watermark is instead carried by the adapter that clients keep training on their own data and that the server aggregates in every round, so these assumptions do not hold and the two settings are not directly comparable. We therefore restrict the comparison below to the federated setting. Table~\ref{tab:method_comparison} summarizes the traceable watermarking schemes for FL along four axes that matter for FFT: black-box verifiability, whether the watermark resides in the distributed adapter, the injection and verification cost, and whether the scheme states a condition under which misattribution cannot occur.

\begin{table}[t]
\vspace{-0.8em}
  \centering
  \caption{Comparison of traceable watermarking methods for FFT. \emph{BB}
  denotes black-box verification. \emph{Adapter} indicates that the watermark
  is carried by the distributed trainable adapter rather than by the frozen
  backbone. \emph{Cost} reports $C_{\text{inj}}$, the number of server-side
  watermark training runs per round, and $C_{\text{ver}}$, the number of
  watermark datasets the verifier must query per suspect model, both as
  functions of the client population $n$. \emph{MA-Guarantee} indicates that
  the scheme states an explicit condition under which misattribution cannot
  occur; we mark \cmark only when such a statement appears in the original
  paper.}
  \label{tab:method_comparison}
  \scalebox{0.75}{
    \begin{tabular}{lcccc}
    \toprule
    Method & BB & Adapter & $C_{\text{inj}}$ / $C_{\text{ver}}$ & MA-Guarantee \\
    \midrule
    FedTracker~\citep{shao2024fedtracker}   & \xmark & \xmark & $\Theta(n)$ / $-$ & \xmark \\
    MFL-Owner~\citep{mfl-owner}      & \cmark & \xmark & $\Theta(n)$ / $\Theta(n)$ & \xmark \\
    EmbTracker~\citep{embtracker}   & \cmark & \xmark & $\Theta(1)$ / $\Theta(n)$ & \xmark \\
    TraMark~\citep{tramark}         & \cmark & \cmark & $\Theta(n)$ / $\Theta(n)$ & \xmark \\
    BEMark (Ours)                   & \cmark & \cmark & $\Theta(n)$ / $\Theta(\log n)$ & \xmark \\
    \rowcolor[rgb]{.9,.9,.9}\textsc{LegoMark} (Ours) & \cmark & \cmark & $\Theta(\log n)$ / $\Theta(\log n)$ & \cmark \\
    \bottomrule
    \end{tabular}%
  }
\end{table}
FedTracker \citep{shao2024fedtracker} embeds a distinct bit string into each client's model and thereby supports client-level traceability, but it requires access to the parameters to extract the watermark during verification.
MFL-Owner~\citep{mfl-owner} targets multi-modal FL models deployed as Embedding-as-a-Service and injects client-specific watermarks by training, for each client, an orthogonal transformation matrix appended after the visual and text encoders. The watermark thus resides in an auxiliary layer rather than in the trained model itself. Moreover, both watermark injection and tracing incur costs that scale linearly with the number of clients.
EmbTracker~\citep{embtracker} achieves black-box traceability by replacing the embedding vector of an identity-derived trigger token, avoiding per-client watermark retraining through a shared watermark embedding. Its watermark, however, resides in the embedding layer, which is left frozen by PEFT and therefore is not part of the adapter that clients actually train and exchange; the protection consequently applies to the full model instance rather than to the fine-tuned adapter itself, and verification still requires querying the trigger of every client. TraMark~\citep{tramark} assigns each client a distinct secret trigger, and thus a distinct watermark dataset, and performs per-client watermark injection on the server, so that the injection cost grows linearly with the client population. Its verification cost grows linearly as well, since the verifier must query the suspect model with the trigger of every client and select the one eliciting the strongest response. We additionally consider BEMark, the intermediate design described in Section~\ref{sec:binary_encoded_message}, which trains each client's adapter on the union of the base watermark datasets indexed by the active bits of its message. This reduces the verification cost to $\Theta(\log n)$, but the injection cost remains $\Theta(n)$. 

As Table~\ref{tab:method_comparison} shows, no prior scheme meets all four criteria at once: black-box traceability is achieved either at a cost linear in $n$, or by placing the watermark outside the adapter that clients actually train, and none states a condition under which misattribution cannot occur. The table also separates the two steps of our design: binary encoding alone (BEMark) reduces verification to $\Theta(\log n)$ but leaves injection linear, and decomposing the watermark into composable bases brings injection down as well. \textsc{LegoMark} combines both with a constant-weight codebook, under which no loss of active bits can turn one client's message into another's, at a $\Theta(\log\log n)$ increase in code length that leaves both costs $\Theta(\log n)$.

\subsection{Algorithm of \textsc{LegoMark}}
\label{app:algorithm}

We provide detailed pseudocode for \textsc{LegoMark}:
constant-weight codebook generation in
Algorithm~\ref{alg:constant_weight_codebook},
one communication round in Algorithm~\ref{alg:legomark},
and watermark verification in Algorithm~\ref{alg:verification}.

\begin{algorithm}[t]
\caption{Constant-Weight Codebook Generation}
\label{alg:constant_weight_codebook}
\SetKwInOut{Input}{Input}
\SetKwInOut{Output}{Output}
\DontPrintSemicolon

\Input{client set $\mathcal{S}$ with $|\mathcal{S}|=n$}
\Output{codebook $\mathcal{C}_w=\{\mathbf{m}_i\}_{i\in\mathcal{S}}$; message length $b$; Hamming weight $w$}

\tcp{Step 1: shortest feasible message length}
$b \leftarrow 1$\;
\While{\textnormal{True}}{
    $w \leftarrow \lceil b/2 \rceil$\;
    \lIf{$\binom{b}{w} \ge n$}{\textbf{break}}
    $b \leftarrow b+1$\;
}

\tcp{Step 2: assign one distinct weight-$w$ message per client}
$\mathcal{C}_w \leftarrow \emptyset$\;
\ForEach{client $i \in \mathcal{S}$}{
    \Repeat{$\mathbf{m}_i \notin \mathcal{C}_w$}{
        sample $\mathcal{K} \subseteq [b]$ uniformly with $|\mathcal{K}|=w$\;
        $\mathbf{m}_i \leftarrow (\mathtt{0},\dots,\mathtt{0}) \in \{\mathtt{0},\mathtt{1}\}^{b}$\;
        \lForEach{$k \in \mathcal{K}$}{$m_{i,k} \leftarrow \mathtt{1}$}
    }
    $\mathcal{C}_w \leftarrow \mathcal{C}_w \cup \{\mathbf{m}_i\}$\;
}

\Return $\mathcal{C}_w$, $b$, $w$\;
\end{algorithm}

\begin{algorithm}[t]
\caption{\textsc{LegoMark}: One Communication Round}
\label{alg:legomark}
\SetKwInOut{Input}{Input}
\SetKwInOut{Output}{Output}
\DontPrintSemicolon

\Input{client set $\mathcal{S}$; \revise{sampled clients $\mathcal{S}_t \subseteq \mathcal{S}$;} watermarked adapters $\{\bm{\theta}_i^{t-1}\}_{i\in\mathcal{S}}$;
codebook $\{\mathbf{m}_i\}_{i\in\mathcal{S}}$; base watermark datasets
$\{\mathcal{D}^{\text{base}}_k\}_{k=1}^{b}$; refinement steps $M$}
\Output{watermarked adapters $\{\bm{\theta}_i^{t}\}_{i\in\mathcal{S}}$}

\BlankLine
\tcp{Stage 1: local training and task-arithmetic aggregation}
\ForEach{client \revise{$i \in \mathcal{S}_t$} \textnormal{\textbf{in parallel}}}{
    $\tilde{\bm{\theta}}_i^t \leftarrow$ local training of $\bm{\theta}_i^{t-1}$ on $\mathcal{D}_i$ for $E$ \revise{epochs}\;
    $\bm{\tau}_i^t \leftarrow \tilde{\bm{\theta}}_i^t - \bm{\theta}_i^{t-1}$\;
}
\revise{$\bar{\bm{\tau}}^t \leftarrow \sum_{i\in\mathcal{S}_t} p_i\, \bm{\tau}_i^t \big/ \sum_{i\in\mathcal{S}_t} p_i$}\;
\lForEach{$i \in \mathcal{S}$}{$\hat{\bm{\theta}}_i^t \leftarrow \bm{\theta}_i^{t-1} + \bar{\bm{\tau}}^t$}

\BlankLine
\tcp{Stage 2: bootstrap learning of watermark bases}

\ForEach{$k\in[b]$}{
    $\mathcal{A}_k \leftarrow
    \{i\in\mathcal{S}\mid
    k\in\mathcal{I}_{\mathtt{1}}(\mathbf{m}_i)\}$\;
}

$\mathcal{K}\leftarrow
\{k\in[b]\mid\mathcal{A}_k\neq\varnothing\}$\; 

$\bm{\theta}^t_{\Delta} \leftarrow \sum_{i\in\mathcal{S}} p_i\, \hat{\bm{\theta}}_i^t$
\tcp*{common anchor}
\ForEach{bit $k \in \mathcal{K}$ \textnormal{\textbf{in parallel}}}{
    $\bm{\theta}^t_{\Delta,k} \leftarrow$ watermark training of $\bm{\theta}^t_{\Delta}$
    on $\mathcal{D}^{\text{base}}_k$ for $E^{\text{wm}}$ epochs\;
    $\Delta^{+,t}_k \leftarrow \bm{\theta}^t_{\Delta,k} - \bm{\theta}^t_{\Delta}$\;
}

\BlankLine
\tcp{Stage 3: composition-aware refinement}

$\{\Delta_k^{+,t}\}_{k\in\mathcal{K}}
\leftarrow
\mathrm{CAR}\bigl(
    \{\hat{\bm{\theta}}_i^t\}_{i\in\mathcal{S}},
    \{\Delta_k^{+,t}\}_{k\in[b]},
    \{\mathbf{m}_i\}_{i\in\mathcal{S}},
    \{\mathcal{A}_k\}_{k\in[b]},
    \{\mathcal{D}^{\text{base}}_k\}_{k\in[b]},
    M,\eta^{\text{wm}}
\bigr)$\;
\tcp{CAR is defined in Algorithm~\ref{alg:composition_refinement}}

\BlankLine
\tcp{Stage 4: message-conditioned composition and injection}
\lForEach{$i \in \mathcal{S}$}{
    $\bm{\theta}_i^{t} \leftarrow \hat{\bm{\theta}}_i^t
    + \frac{1}{h(\mathbf{m}_i)}\sum_{k \in \mathcal{I}_{\mathtt{1}}(\mathbf{m}_i)} \Delta^{+,t}_k$
}

\Return $\{\bm{\theta}_i^{t}\}_{i\in\mathcal{S}}$\;
\end{algorithm}

\begin{algorithm}[t]
\caption{\textsc{LegoMark}: Watermark Verification and Attribution}
\label{alg:verification}
\SetKwInOut{Input}{Input}
\SetKwInOut{Output}{Output}
\DontPrintSemicolon

\Input{suspect model $\mathcal{M}$; base watermark datasets
$\{\mathcal{D}^{\text{base}}_k\}_{k=1}^{b}$ with each of size $N^{\text{wm}}$; codebook
$\mathcal{C}_w=\{\mathbf{m}_i\}_{i\in\mathcal{S}}$; Hamming weight $w$;
verification threshold $\nu$}
\Output{verification outcome}

\BlankLine
\tcp{Step 1: query the base datasets and decode each bit}
\ForEach{bit $k = 1,\dots,b$}{
    $R_k \leftarrow \bigl| \{\, (x,y) \in \mathcal{D}^{\text{base}}_k
    \mid \mathcal{M}(x) = y \,\} \bigr|$
    \tcp*{hits on secret triggers}
    $s_k \leftarrow R_k / N^{\text{wm}}$\;
    $m'_k \leftarrow \mathbb{I}\left[\, s_k \ge \nu \,\right]$\;
}
$\mathbf{m}' \leftarrow (m'_1,\dots,m'_b)$;\quad
$w' \leftarrow h(\mathbf{m}')$\;

\BlankLine
\tcp{Step 2: constant-weight check and attribution}
\uIf{$w' = 0$}{
    \Return \texttt{No Watermark Detected}
}
\uElseIf{$w' = w$ \textnormal{\textbf{and}} $\mathbf{m}' \in \mathcal{C}_w$}{
    $i^{*} \leftarrow$ the client with $\mathbf{m}_{i^{*}} = \mathbf{m}'$\;
    \Return \texttt{Attribute to $i^{*}$}
    
}
\Else{
    \Return \texttt{Abstention}

}
\end{algorithm}

\subsection{Detailed Settings}
\label{app:ft_settings}

\textbf{Dataset Settings.}
For each downstream task, we use up to $50{,}000$ training examples
and $10{,}000$ evaluation examples. When a split exceeds the
corresponding limit, we uniformly sample examples without replacement
using the experiment seed; otherwise, we use the entire split.
We use the validation splits of SNLI, SST-$2$, and BoolQ, and the test
splits of AG-News, DBpedia-$14$, and Banking$77$ for centralized evaluation.
Training examples are sampled before client partitioning.
For the IID setting, we randomly partition the training data into
approximately equal-sized client subsets. For the non-IID setting,
we induce label skew using class-wise Dirichlet partitioning with
concentration parameter $0.5$, unless otherwise specified.

\textbf{Fine-Tuning Settings.}
Unless otherwise specified, local task training uses AdamW with a
learning rate of $2\times10^{-4}$ and one local epoch per communication
round. We use a per-GPU micro-batch size of $2$ and accumulate gradients
over $8$ steps, yielding an effective batch size of $128$ when training
across eight GPUs. LoRA is applied to the query, key, and value
projections in all transformer layers, with rank $r=32$, scaling
$\alpha_{\mathrm{LoRA}}/r=4$ (i.e., $\alpha_{\mathrm{LoRA}}=128$),
and dropout $0.1$. The pretrained backbone remains frozen.
Training uses BF$16$ mixed precision and a maximum sequence length
of $512$ tokens.
Independent watermark training uses a learning rate of $10^{-4}$
for $5$ epochs, with a per-GPU batch size of $2$ and no gradient
accumulation.


\subsection{Discussion of the Z-Channel Model} \label{sec:discussion_on_Zchannel} The Z-channel models the degradation of watermark signals in a single leaked adapter caused by post-processing such as pruning, quantization, or continued fine-tuning. In these cases, an active bit may weaken and be decoded as $\mathtt{0}$, whereas a $\mathtt{0}\to\mathtt{1}$ transition would require the model to generate the multi-token target response of a secret trigger not intentionally embedded. We next discuss two scenarios in which the Z-channel assumption may fail, both of which fall outside our threat model. 

\textbf{Informed Forgery.} If an adversary obtains the secret watermark information, including the triggers, their target responses, and the codebook, it may deliberately induce errors outside the Z-channel model. The adversary may suppress one active bit while activating an inactive one, thereby transforming the original message into a different valid message with the same Hamming weight. Such a transformation passes both the constant-weight check and exact message matching, resulting in misattribution. Activating a target bit, however, requires its secret trigger and target response, without which the adversary lacks the supervision needed to learn the watermark behavior. As in conventional trigger-based watermarking, \textsc{LegoMark} therefore assumes that the watermark information remains secret, and informed forgery following its disclosure is excluded from our threat model.

\textbf{Collusion.} When multiple watermarked adapters are combined, e.g., through parameter averaging, the resulting model may inherit watermark signals from several client messages. Consequently, a bit that is inactive in one client's message may become active because another colluding client's message contains $\mathtt{1}$ at that position, which violates the single-source assumption underlying the Z-channel model. Combining multiple messages may also disrupt the constant-weight structure, causing the recovered message to fall outside $\mathcal C_w$ and the verifier to withhold attribution. The constant-weight check, however, provides no formal guarantee against collusion: a merged model may still decode to a valid message assigned to an innocent client. For example, combining adapters carrying $\mathtt{1100}$ and $\mathtt{1010}$ could, after nonlinear parameter interaction and thresholded decoding, yield $\mathtt{0110}$ if the shared first bit is suppressed while the two non-shared bits remain detectable. Although this outcome requires a specific pattern of signal suppression and retention, it cannot be ruled out. \revise{We provide a case study of client collusion in Appendix~\ref{app:collusion}}.


\subsection{Overhead of Constant-Weight Codebooks}
\label{app:overhead}

In this section, we formalize the message-length overhead introduced by the
constant-weight constraint of Section~\ref{sec:hamming_coding}. For an unconstrained nonzero binary codebook, $b_{\text{rand}}(n) = \lceil \log_2 (n+1) \rceil$ bits suffice for an FFT system with 
$n$ clients; asymptotically, $b_{\text{rand}}(n) = \log_2 n + O(1)$. A constant-weight codebook draws messages only from
$\mathcal{C}_w^f$, whose size is $\binom{b}{w}$, and \textsc{LegoMark}
sets $w = \lceil b/2 \rceil$, giving
\begin{equation}
    b_{\text{cw}}(n)
    \;=\;
    \min\Bigl\{\, b \in \mathbb{N} \;\Bigm|\;
    \tbinom{b}{\lceil b/2 \rceil} \ge n \,\Bigr\}.
    \label{eq:bcw}
\end{equation}
The minimum in \eqref{eq:bcw} is well defined because
$\binom{b}{\lceil b/2\rceil}$ is strictly increasing in $b$, and it is
the quantity computed by the codebook construction. The following
Proposition~\ref{prop:overhead} shows that $b_{\text{cw}}(n)$ exceeds $b_{\text{rand}}(n)$ by
only $\Theta(\log\log n)$ bits. Therefore, the constant-weight constraint adds only
a lower-order message-length overhead and does not change the asymptotic
logarithmic scaling of \textsc{LegoMark}'s injection and verification costs.

\begin{proposition}[Message-Length Overhead]
\label{prop:overhead}
As $n\to\infty$, the minimum message length required by the
constant-weight codebook satisfies
$b_{\text{cw}}(n) = \log_2 n + \tfrac{1}{2}\log_2\log_2 n + O(1)$,
and therefore
\begin{equation*}
b_{\text{cw}}(n)-b_{\text{rand}}(n)
=
\tfrac{1}{2}\log_2\log_2 n+O(1),
\end{equation*}
i.e., the overhead grows as $\Theta(\log\log n)$. In particular,
$b_{\text{cw}}(n)=\Theta(\log n)$ because $\log\log n=o(\log n)$. 
\end{proposition}
\begin{proof}
By Stirling's approximation, $a! \sim \sqrt{2\pi a}\,(a/e)^{a}$, the
central binomial coefficient satisfies
$\binom{b}{\lceil b/2 \rceil} = \Theta\bigl(2^{b}/\sqrt{b}\bigr)$
(for even $b$, $\binom{b}{b/2} \sim 2^{b}/\sqrt{\pi b/2}$; odd $b$
differs only by a constant factor), hence we have
\begin{equation}
    \log_2 \tbinom{b}{\lceil b/2 \rceil}
    = b - \tfrac{1}{2}\log_2 b + O(1).
    \label{eq:logcap}
\end{equation}
By \eqref{eq:bcw}, $b_{\text{cw}}(n)$ is the smallest $b$ for which
the left-hand side of \eqref{eq:logcap} is at least $\log_2 n$, so
$b_{\text{cw}}(n)$ satisfies
\begin{equation}
    b - \tfrac{1}{2}\log_2 b = \log_2 n + O(1).
    \label{eq:bcw_n}
\end{equation}
Since $\tfrac{1}{2}\log_2 b$ is of lower order than $b$, the leading
balance in \eqref{eq:bcw_n} gives the first-order solution
$b = \log_2 n + O(\log\log n)$. Substituting it into the slowly
varying correction term yields
$\tfrac{1}{2}\log_2 b = \tfrac{1}{2}\log_2\log_2 n + o(1)$, and hence
$b_{\text{cw}}(n) = \log_2 n + \tfrac{1}{2}\log_2\log_2 n + O(1)$.
Subtracting $b_{\text{rand}}(n) = \log_2 n + O(1)$ yields the stated
gap.
\end{proof}


\textbf{Numerical comparison.} Table~\ref{tab:overhead} lists the minimum code lengths for different $n$. The overhead remains one to three bits for the client populations shown, and its relative
contribution vanishes as $n$ grows.

\begin{table}[t]
\centering
\caption{Minimum message length for $n$ clients under an unconstrained
codebook and under the constant-weight codebook of
\textsc{LegoMark}.}
\label{tab:overhead}
\scalebox{0.8}{
\begin{tabular}{lccc}
\toprule
$n$ & $b_{\text{rand}}$ & $b_{\text{cw}}$ ($w$) & overhead \\
\midrule
$20$    & $5$  & $6$  ($3$) & $1$ \\
$100$   & $7$  & $9$  ($5$) & $2$ \\
$1{,}000$  & $10$ & $13$ ($7$) & $3$ \\
$10{,}000$ & $14$ & $16$ ($8$) & $2$ \\
\bottomrule
\end{tabular}
}
\end{table}

\subsection{Complexity Analysis}
\label{app:complexity}

\subsubsection{Injection, Composition, and Verification}
\textbf{Injection.} \textsc{LegoMark} learns the $b$ watermark bases in two
stages. Bootstrap learning trains each base independently on its own base
dataset for $E^{\text{wm}}$ epochs, which amounts to
$M = b \cdot \frac{N^{\text{wm}}}{B^{\text{wm}}} \cdot E^{\text{wm}}$
gradient steps in total, where $N^{\text{wm}}$ is the size of each base
watermark dataset and $B^{\text{wm}}$ the watermark batch size.
Composition-aware refinement is then given the same budget of $M$ steps,
distributed over the $b$ bases in cyclic order, so that every base receives
$M/b$ steps in each stage. The total watermark optimization per communication
round is therefore $2M$ gradient steps, i.e., a constant factor of two over a
single-stage scheme. Since $N^{\text{wm}}$, $B^{\text{wm}}$ and $E^{\text{wm}}$
are fixed budgets independent of $n$, and $b = \Theta(\log n)$
(Appendix~\ref{app:overhead}), we have $C_{\text{inj}} = 2b = \Theta(\log n)$
and $2M = \Theta(\log n)$ gradient steps per round.

\textbf{Composition.} Assembling the $n$ client models from the learned bases requires $\Theta(n w d)$ parameter-wise operations per round, where $w=h(\mathbf{m}_i)$ is the number of active bits and $d$ the number of trainable parameters. This term is linear in $n$ and is excluded from $C_{\text{inj}}$ by definition, as it involves neither gradient computation nor inference: it is comparable, up to the factor $w$, to the parameter-wise aggregation the server already performs in every round, and negligible relative to the $2M$ gradient steps.

\textbf{Verification.} Verification is unaffected by the two-stage design. The
verifier queries each of the $b$ base watermark datasets once, giving
$C_{\text{ver}} = b = \Theta(\log n)$, or $b N^{\text{wm}} = \Theta(\log n)$
output-generation queries in total. Matching the recovered message against the codebook
is a $\Theta(b)$ table lookup and requires no access to the model.

\subsubsection{\revise{Compact Server-Side Storage and Adapter Construction}}
\label{app:compact_storage}

\revise{Section~\ref{sec:main_results} measures efficiency by watermark injection and verification cost. A further concern is the remaining server workload: the \textsc{LegoMark} server provides a personalized adapter to every client, so a direct implementation would store $n$ adapters and construct each one separately. In this section we show that \textsc{LegoMark}'s compositional structure removes this overhead, so that both storage and construction depend on the message length $b$ rather than on $n$.}

\revise{
\textbf{Compact representation.}
All clients start from a common initial adapter $\theta^0$, and each client $i$ keeps a fixed message $\mathbf{m}_i$ with Hamming weight $w_i = h(\mathbf{m}_i)$ throughout training. In round $t$, the server applies the same aggregated task vector $\bar{\tau}^t$ to every client's adapter and then adds the client's selected watermark bases:
\begin{equation*}
    \theta_i^t = \theta_i^{t-1} + \bar{\tau}^t + \frac{1}{w_i}\sum_{k \in \mathcal{I}_\mathtt{1}(\mathbf{m}_i)} \Delta_k^{+,t}.
\end{equation*}
Since $\theta^0$, $\mathcal{I}_\mathtt{1}(\mathbf{m}_i)$, and $w_i$ do not change across rounds, unrolling this recurrence gives
\begin{equation}
    \label{eq:compact}
    \theta_i^t = G^t + \frac{1}{w_i}\sum_{k \in \mathcal{I}_\mathtt{1}(\mathbf{m}_i)} \Gamma_k^t,
    \qquad \text{where} \quad 
    G^t = \theta^0 + \sum_{s=1}^{t} \bar{\tau}^s,
    \qquad
    \Gamma_k^t = \sum_{s=1}^{t} \Delta_k^{+,s},
\end{equation}
and $\Delta_k^{+,s} := 0$ for bit positions not used by any message. Every personalized adapter is thus determined by one shared component $G^t$, which accumulates the main-task updates, and $b$ accumulated watermark bases $\{\Gamma_k^t\}_{k=1}^{b}$, which are combined according to the client's message.
}

\revise{\textbf{Storage and construction cost.}
By Eq.~\ref{eq:compact}, the server only needs to retain $G^t$ and $\{\Gamma_k^t\}_{k=1}^{b}$, together with the codebook ($nb$ bits). After each round it updates them with one addition each, $G^t = G^{t-1} + \bar{\tau}^t$ and $\Gamma_k^t = \Gamma_k^{t-1} + \Delta_k^{+,t}$. Persistent adapter storage therefore drops from $nd$ to $(b+1)d$, that is, from $\Theta(n)$ to $\Theta(\log n)$. Client $i$'s adapter is constructed on demand with $w_i + 1$ adapter-sized additions and requires no gradient computation, so constructing all adapters costs $O(nwd)$ element-wise operations per round.}

\subsection{Verification Threshold and Conditional Attribution Reliability}
\label{app:threshold}

This section describes the verification threshold used by \textsc{LegoMark}
and clarifies the conditions underlying its attribution reliability. Under the
Z-channel model, constant-weight coding prevents misattribution caused solely
by losses of active bits. When inactive bits can be falsely activated,
reliability additionally depends on their false-activation probabilities.

\textbf{Bit Decisions.}
Each base watermark dataset $\mathcal{D}^{\text{base}}_k$ contains
$N^{\text{wm}}$ inputs carrying its trigger, each paired with the target
response. Given a suspect model $\mathcal{M}$, the verifier computes
\begin{equation*}
R_k
=
\sum_{(x,y)\in\mathcal{D}^{\text{base}}_k}
\mathbb{I}\!\left[\mathcal{M}(x)=y\right],
\qquad
s_k=\frac{R_k}{N^{\text{wm}}},
\end{equation*}
where $R_k\in\{0,\ldots,N^{\text{wm}}\}$ counts exact matches to the target
response, and recovers the bit as $m'_k=\mathbb{I}[s_k\geq\nu]$. The verifier
attributes the model only when the recovered message $\mathbf{m}'$ exactly
matches an assigned client message; otherwise, it abstains when
$\mathbf{m}'\neq\mathbf{0}$ and reports non-detection when
$\mathbf{m}'=\mathbf{0}$.

\textbf{Reliability under the Z-Channel Model.}
Let $\mathbf{m}_i$ be the message assigned to the source client $i$, with
Hamming weight $w$. Under the Z-channel model, decoding errors can only turn
active bits from $\mathtt{1}$ into $\mathtt{0}$. Any nonempty error pattern
therefore reduces the recovered weight below $w$, preventing the recovered
message from matching any assigned constant-weight message. As established in
Proposition~\ref{prop:detection}, such errors lead to abstention or
non-detection rather than misattribution. This property requires neither
independence among bit errors nor a bound on the number of active bits lost;
it is unconditional whenever the Z-channel model holds. The remainder of this
section addresses the case where it does not.

\textbf{Conditional Reliability beyond the Z-Channel Model.}
\revise{False activations cannot be excluded for general trained or post-processed models. Proposition~\ref{prop:detection} considers only $\mathtt{1}\to\mathtt{0}$ errors; we first generalize it to arbitrary error patterns. For a message $\mathbf{m}$ and a decoded message $\mathbf{m}'$, let
$e_{10} = \big|\{k : m_k = 1,\ m'_k = 0\}\big|$ and 
    $e_{01} = \big|\{k : m_k = 0,\ m'_k = 1\}\big|$}
\revise{denote the numbers of $1 \to 0$ and $0 \to 1$ errors, respectively. We have the following Proposition~\ref{prop:general}.}

\begin{proposition}[\revise{Misattribution under Arbitrary Errors}]
\label{prop:general}
\revise{Let $\mathbf{m} \in \mathcal{C}_w$ and let $\mathbf{m}'$ be the decoded message. Then $h(\mathbf{m}') = w - e_{10} + e_{01}$, and:}
\begin{enumerate}[label=(\roman*)]
    \item \revise{every nonempty unidirectional error pattern ($e_{10} = 0$ or $e_{01} = 0$, but not both) yields $h(\mathbf{m}') \neq w$ and is detected by the weight check;}
    \item \revise{$\mathbf{m}'$ can equal another message in $\mathcal{C}_w$ only if $e_{10} = e_{01} \geq 1$.}
\end{enumerate}
\end{proposition}

\begin{proof}
\revise{Each $1 \to 0$ error decreases the Hamming weight by one and each $0 \to 1$ error increases it by one, which gives $h(\mathbf{m}') = w - e_{10} + e_{01}$. If exactly one of $e_{10}$ and $e_{01}$ is nonzero, then $h(\mathbf{m}') \neq w$, proving (i). Every message in $\mathcal{C}_w$ has weight $w$, so $\mathbf{m}' \in \mathcal{C}_w$ requires $e_{10} = e_{01}$, and $\mathbf{m}' \neq \mathbf{m}$ requires at least one error, proving (ii).}
\end{proof}

\revise{Proposition~\ref{prop:detection} is the special case $e_{01}=0$. Misattribution therefore requires at least one false activation together with exactly as many lost active bits, and the resulting message must also be assigned to another client. The bound below uses only the first of these requirements and is thus conservative.}

Let $\mathcal{I}_{\mathtt{0}}(\mathbf{m}_i)
=\{k\in[b]\mid m_{i,k}=\mathtt{0}\}$
denote the inactive positions of client $i$. For a specified distribution of
suspect models originating from client $i$, define the false-activation
probability
\begin{equation*}
q_{i,k}(\nu)
=
\Pr\!\left(s_k\geq\nu\mid \text{source}=i\right),
\qquad k\in\mathcal{I}_{\mathtt{0}}(\mathbf{m}_i),
\end{equation*}
where the probability is taken over the specified randomness in model
training, post-processing, and, if applicable, output generation, with the
watermark datasets and the codebook held fixed. Since every assigned message
has weight $w$, an incorrect attribution requires at least one originally
inactive position to be decoded as active. The union bound therefore gives
\begin{equation*}
\begin{aligned}
\Pr(\text{misattribution}\mid \text{source}=i)
&\leq
\Pr\!\left(
\exists\, k\in\mathcal{I}_{\mathtt{0}}(\mathbf{m}_i):m'_k=\mathtt{1}
\mid \text{source}=i
\right)\\
&\leq
\sum_{k\in\mathcal{I}_{\mathtt{0}}(\mathbf{m}_i)}q_{i,k}(\nu).
\end{aligned}
\end{equation*}
In particular, if $q_{i,k}(\nu)\leq\epsilon$ for every inactive position, then
$\Pr(\text{misattribution}\mid \text{source}=i)\leq\min\{1,(b-w)\epsilon\}$.
This bound requires no independence across bit decisions. It is conditional on
the false-activation probabilities of the suspect models under consideration,
and it does not establish that these probabilities remain small under
arbitrary post-processing.

For a watermark-free model, an attribution to any client is a false
attribution. Writing $q_{0,k}(\nu)$ for its probability of activating position
$k$, the same reasoning yields
\begin{equation*}
\Pr(\text{false attribution})
\leq
\min\Bigl\{1,\ \textstyle\sum_{k=1}^{b}q_{0,k}(\nu)\Bigr\}.
\end{equation*}
These bounds connect attribution reliability to false activations without assuming that watermark-free and watermarked models share the same response distribution.

\revise{\textbf{False Attribution on Unwatermarked Adapters.}
We estimate the false-activation probabilities $q_{0,k}(\nu)$ defined above on adapters that carry no watermark. We train FedAvg adapters on SNLI, AG-News, and DBPedia-14 under IID and non-IID data with three random seeds each, and query each of the resulting 18 adapters with all 100 watermark datasets, i.e., $10{,}000$ trigger queries per adapter and $180{,}000$ in total. No query returns its target response. Every dataset therefore has a hit rate of $s_k=0$, so no bit is activated at any threshold $\nu\in(0,1]$, and each adapter is decoded as \emph{no watermark detected} regardless of which $b$ datasets the codebook uses. Treating the $1{,}800$ bit decisions (18 adapters $\times$ 100 datasets) as independent, zero activations give a 95\% upper confidence bound of $0.17\%$ on the per-bit false-activation probability by the rule of three.}

\textbf{Threshold Setting.}
For a fixed distribution of suspect models and a fixed query protocol, the
false-activation probabilities $q_{i,k}(\nu)$ are nonincreasing in $\nu$.
Increasing the threshold therefore cannot increase the false-activation
upper bound derived above, but it may also suppress weakened active bits
and reduce successful attribution. The threshold thus controls a trade-off
between retaining active bits and suppressing false activations.
We use $\nu=0.5$ in our experiments, which with $N^{\text{wm}}=100$
requires at least $50$ exact target-response matches to activate a bit.
This is an empirical operating threshold rather than a statistically
certified threshold for a prescribed misattribution probability.
Its evaluated behavior is reported through the attribution outcomes.

\subsection{Additional Results}

\begin{table*}

  \centering

  \caption{MTA and SAR on three additional datasets under IID and non-IID data.
  }

  \scalebox{0.82}{

    \begin{tabular}{lccccccc}

    \toprule

    \multirow{2}[2]{*}{Method} & \multicolumn{2}{c}{SST-$2$} & \multicolumn{2}{c}{BoolQ} & \multicolumn{2}{c}{Banking$77$}   &

    Avg.\\

    \cmidrule(r){2-3} \cmidrule(r){4-5} \cmidrule(r){6-7} 

          & MTA   & SAR  & MTA   & SAR & MTA   & SAR  & MTA  \\

    \midrule

    \emph{IID} \\

    FedAvg & $96.29_{\pm 0.17}$ & $-$  & $87.67_{\pm 0.49}$ & $-$ & $89.16_{\pm 0.29}$ & $-$ & $91.04$ \\

    \rowcolor[rgb]{.9,.9,.9}\textsc{LegoMark} & $96.30_{\pm 0.01}$ &  $100.0$ & $86.97_{\pm 0.16}$ &  $100.0$ & $88.23_{\pm 0.31}$ & $100.0$  & $90.50$ \\

    \midrule
    \midrule

    \emph{Non-IID} \\
    FedAvg & $94.92_{\pm 0.86}$ & $-$  & $74.67_{\pm 12.4}$ & $-$ & $86.92_{\pm 0.53}$ & $-$ & $85.50$ \\
    
    \rowcolor[rgb]{.9,.9,.9}\textsc{LegoMark} & $92.59_{\pm 4.97}$ &  $100.0$ & $75.93_{\pm 3.92}$ &  $100.0$ & $85.62_{\pm 0.89}$ & $100.0$  & $84.71$ \\

    \bottomrule

    \end{tabular}%

    }

  \label{tab:additional_datasets}%

\end{table*}%

\subsubsection{Additional Results on More Tasks}
\label{app:more_downstream}

We further evaluate \textsc{LegoMark} on three additional downstream tasks: sentiment classification on SST-$2$~\citep{sst2}, yes/no question answering on BoolQ~\citep{boolq}, and banking intent classification on Banking$77$~\citep{banking77}.
Table~\ref{tab:additional_datasets} reports the results under IID and non-IID data distributions.
\textsc{LegoMark} achieves $100\%$ SAR across all six settings, demonstrating accurate client attribution across these additional tasks. Relative to the watermark-free FedAvg baseline, \textsc{LegoMark} reduces average MTA by $0.54$ percentage points under IID data and $0.79$ percentage points under non-IID data.
Under IID data, the MTA difference remains below one percentage point on every dataset.
Under non-IID data, the effect varies across tasks: MTA decreases by $2.33$ and $1.30$ percentage points on SST-$2$ and Banking$77$, respectively, while increasing by $1.26$ percentage points on BoolQ.
These results demonstrate that \textsc{LegoMark} maintains complete attribution with a modest average utility cost across the additional tasks.

\begin{table*}

  \centering

  \caption{MTA and SAR on Mistral-$7$B-v$0.3$ and LLaMA-$3.1$-$8$B under IID and non-IID data.
  }

  \scalebox{0.82}{

    \begin{tabular}{lccccccc}

    \toprule

    \multirow{2}[2]{*}{Method} & \multicolumn{2}{c}{AG-News} & \multicolumn{2}{c}{DBPedia-$14$} & \multicolumn{2}{c}{SNLI}   &

    Avg.\\

    \cmidrule(r){2-3} \cmidrule(r){4-5} \cmidrule(r){6-7} 

          & MTA   & SAR  & MTA   & SAR & MTA   & SAR  & MTA  \\

    \midrule

    \emph{Mistral-$7$B-v$0.3$ -- IID} \\

    FedAvg & $92.46_{\pm 0.03}$ & $-$  & $99.14_{\pm 0.12}$ & $-$ & $92.84_{\pm 0.16}$ & $-$ & $94.81$ \\

    \rowcolor[rgb]{.9,.9,.9}\textsc{LegoMark} & $92.04_{\pm 0.18}$ &  $100.0$ & $99.10_{\pm 0.12}$ &  $100.0$ & $92.15_{\pm 0.46}$ & $100.0$  & $94.43$ \\


    \emph{Mistral-$7$B-v$0.3$ -- Non-IID} \\

    FedAvg &  $86.85_{\pm 5.51}$ & $-$ & $99.01_{\pm 0.25}$ & $-$  & $86.22_{\pm 10.7}$ &  $-$ & $90.69$ \\

    \rowcolor[rgb]{.9,.9,.9}\textsc{LegoMark} & $90.42_{\pm 1.44}$ &  $100.0$ & $98.99_{\pm 0.23}$ &  $100.0$ & $88.96_{\pm 3.04}$ & $100.0$  & $92.79$ \\
    
    \midrule
    \midrule

    \emph{LLaMA-$3.1$-$8$B -- IID} \\
    
    FedAvg & $92.23_{\pm 0.04}$ & $-$  & $99.15_{\pm 0.11}$ & $-$ & $92.04_{\pm 0.16}$ & $-$ & $94.47$ \\
    
    \rowcolor[rgb]{.9,.9,.9}\textsc{LegoMark} & $91.94_{\pm 0.06}$ &  $100.0$ & $99.09_{\pm 0.11}$ &  $100.0$ & $91.46_{\pm 0.17}$ & $100.0$  & $94.16$ \\


    \emph{LLaMA-$3.1$-$8$B -- Non-IID} \\
    
    FedAvg & $88.84_{\pm 3.03}$ & $-$  & $99.01_{\pm 0.26}$ & $-$ & $86.06_{\pm 8.05}$ & $-$ & $91.30$ \\
    
    \rowcolor[rgb]{.9,.9,.9}\textsc{LegoMark} & $88.21_{\pm 2.96}$ &  $100.0$ & $98.95_{\pm 0.25}$ &  $100.0$ & $85.46_{\pm 6.99}$ & $100.0$  & $90.87$ \\

    \bottomrule

    \end{tabular}%

    }

  \label{tab:mistral_results}%

\end{table*}%
\subsubsection{Additional Models}
\label{app:additional_models}

We further evaluate \textsc{LegoMark} using Mistral-$7$B-v$0.3$~\citep{mistral7b} and LLaMA-$3.1$-$8$B~\citep{llama3} on AG-News, DBPedia-$14$, and SNLI under IID and non-IID data distributions.
As shown in Table~\ref{tab:mistral_results}, \textsc{LegoMark} achieves $100\%$ SAR across all twelve settings, demonstrating accurate client attribution on both additional backbones.

Under IID data, the average MTA reductions relative to FedAvg are $0.38$ percentage points for Mistral and $0.31$ percentage points for LLaMA.
Under non-IID data, \textsc{LegoMark} achieves an average MTA of $92.79\%$ on Mistral, compared with $90.69\%$ for FedAvg, while reducing average MTA by $0.43$ percentage points on LLaMA.
Across both models and data distributions, no individual dataset exhibits an MTA reduction greater than $0.69$ percentage points.
These results support the applicability of \textsc{LegoMark} across different language model backbones, with complete attribution and limited impact on main-task utility.

\begin{table*}[t]

  \centering

  \caption{MTA and SAR as the number of clients increases from $20$ to $100$.
  }

  \scalebox{0.72}{
    \begin{tabular}{lcccccccccc}

    \toprule

    \multirow{2}[2]{*}{Method} & \multicolumn{2}{c}{$n=20$} & \multicolumn{2}{c}{$n=40$} & \multicolumn{2}{c}{$n=60$} & \multicolumn{2}{c}{$n=80$}  &

    \multicolumn{2}{c}{$n=100$} \\

    \cmidrule(r){2-3} \cmidrule(r){4-5} \cmidrule(r){6-7} \cmidrule(r){8-9} \cmidrule(r){10-11}

          & MTA   & SAR  & MTA   & SAR & MTA   & SAR & MTA   & SAR & MTA   & SAR  \\

    \midrule

    FedAvg & $92.65_{\pm 0.09}$ & $-$ & $92.66_{\pm 0.12}$ & $-$ & $92.51_{\pm 0.02}$ & $-$ & $92.33_{\pm 0.10}$ & $-$ & $92.36_{\pm 0.08}$ &  $-$ \\

    \rowcolor[rgb]{.9,.9,.9}\textsc{LegoMark} & $92.54_{\pm 0.03}$ & $100.0$ & $92.44_{\pm 0.08}$ & $100.0$ & $92.29_{\pm 0.01}$ & $100.0$ & $92.20_{\pm 0.05}$ & $100.0$ & $92.16_{\pm 0.04}$ & $99.00_{\pm 1.00}$  \\

    \bottomrule

    \end{tabular}%
    }

  \label{tab:scale_main_results}%

\end{table*}%

\subsubsection{Utility and Traceability at Scale}
\label{app:scalability_results}

Table~\ref{tab:scale_main_results} reports \textsc{LegoMark}'s MTA and SAR as the number of clients increases from $20$ to $100$.
\textsc{LegoMark} maintains MTA close to the watermark-free FedAvg baseline across all evaluated client populations, with reductions ranging from $0.11$ to $0.22$ percentage points.
As $n$ increases, its MTA decreases slightly from $92.54\%$ to $92.16\%$, while FedAvg also exhibits a small decrease from $92.65\%$ to $92.36\%$.
For client attribution, \textsc{LegoMark} achieves $100\%$ SAR for $n\leq80$ and retains $99.00\%$ SAR and $1.00\%$ AbR at $n=100$. 
These results complement the runtime analysis in the main text, showing that \textsc{LegoMark} supports larger client populations while preserving main-task utility and near-perfect attribution.

\begin{table}[t]
  \centering
\caption{\revise{MTA ($\%$) with standard deviations of FedAvg and \textsc{LegoMark} under partial participation with $n=100$ clients on SNLI for $T=10$ rounds.}}
  \label{tab:client_sampling_full_results}
  \scalebox{0.8}{
    \begin{tabular}{lcccc}
    \toprule
    \revise{Method} & \revise{$\rho=0.1$} & \revise{$\rho=0.2$} & \revise{$\rho=0.3$} & \revise{$\rho=0.4$} \\
    \midrule
    \revise{\textit{IID}} \\    
    \revise{FedAvg} & \revise{$92.46_{\pm 0.09}$} & \revise{$92.47_{\pm 0.06}$} & \revise{$92.47_{\pm 0.06}$} & \revise{$92.44_{\pm 0.06}$} \\
    \rowcolor[rgb]{.9,.9,.9}\revise{\textsc{LegoMark}} & \revise{$92.24_{\pm 0.09}$} & \revise{$92.30_{\pm 0.05}$} & \revise{$92.32_{\pm 0.01}$} & \revise{$92.31_{\pm 0.02}$} \\
    \midrule
    \midrule
    \revise{\textit{Non-IID}} \\
    \revise{FedAvg} & \revise{$90.75_{\pm 2.52}$} & \revise{$89.92_{\pm 2.91}$} & \revise{$91.06_{\pm 1.56}$} & \revise{$91.12_{\pm 0.94}$} \\
    \rowcolor[rgb]{.9,.9,.9}\revise{\textsc{LegoMark}} & \revise{$90.41_{\pm 2.22}$} & \revise{$90.47_{\pm 2.51}$} & \revise{$91.26_{\pm 1.14}$} & \revise{$91.40_{\pm 0.69}$} \\
    \bottomrule
    \end{tabular}%
  }
\end{table}
\subsubsection{Complete Partial Participation Results}
\label{app:client_sampling}
We present the partial participation results with standard deviations in Table~\ref{tab:client_sampling_full_results}.

\begin{table}[t]
  \centering
\caption{\revise{Full results of ablation of task arithmetic, \textsc{bs} and \textsc{car} on SNLI, AG-News and DBPedia-$14$ with non-IID data.}}
  \label{tab:ablation_full_results}
  \scalebox{0.85}{
    \begin{tabular}{lcccccc}
    \toprule
    Method & MTA & SAR & MAR & AbR & NWR & FAR \\
    \midrule
    w/o \textsc{ta} & \revise{$88.61_{\pm4.63}$} & \revise{$3.89_{\pm 5.36}$} & \revise{$0.00$} & \revise{$96.11_{\pm 5.36}$} & \revise{$0.00$} & \revise{$63.52_{\pm 6.67}$} \\
    w/o \textsc{car}    & \revise{$91.99_{\pm 6.66}$} & \revise{$5.00_{\pm 2.50}$} & \revise{$0.00$} & \revise{$94.44_{\pm 2.68}$} & \revise{$0.56_{\pm 0.96}$} & \revise{$0.00$} \\
    w/o \textsc{bs}     & \revise{$92.24_{\pm 6.27}$} & \revise{$95.56_{\pm 7.70}$} & \revise{$0.00$} & \revise{$4.44_{\pm 7.70}$} & \revise{$0.00$} & \revise{$0.00$} \\
    \rowcolor[rgb]{.9,.9,.9}\textsc{LegoMark} & \revise{$92.66_{\pm 5.72}$} & \revise{$100.00$} & \revise{$0.00$} & \revise{$0.00$} & \revise{$0.00$} & \revise{$0.00$} \\
    \bottomrule
    \end{tabular}%
  }
\end{table}

\subsubsection{Full Ablation Results}
\label{app:full_ablation_results}
We present the ablation results with standard deviations in Table~\ref{tab:ablation_full_results}.

\begin{table*}[t]

  \centering

  \caption{MTA and SAR under different numerical precisions.
  }

  \scalebox{0.72}{
    \begin{tabular}{lcccccccc}
    \toprule
    \multirow{2}[2]{*}{Method} & \multicolumn{2}{c}{FP$32$} & \multicolumn{2}{c}{FP$16$} & \multicolumn{2}{c}{INT$8$} & \multicolumn{2}{c}{INT$4$}  \\
    \cmidrule(r){2-3} \cmidrule(r){4-5} \cmidrule(r){6-7} \cmidrule(r){8-9} 
          & MTA   & SAR  & MTA   & SAR & MTA   & SAR & MTA   & SAR  \\
    \midrule
    \rowcolor[rgb]{.9,.9,.9}\textsc{LegoMark} & $92.54_{\pm 0.03}$ & $100.0$ & $92.54_{\pm 0.04}$ & $100.0$ & $92.35_{\pm 0.03}$ & $100.0$ & $92.24_{\pm 0.04}$ & $100.0$  \\

    \bottomrule

    \end{tabular}%
    }

  \label{tab:quantization}%

\end{table*}%

\begin{table*}[t]

  \centering

  \caption{Original-task accuracy, SAR, and new-task accuracy after $1$, $3$, and $5$ epochs of further fine-tuning on AG-News.
  }

  \scalebox{0.72}{
    \begin{tabular}{lccccccccc}
    \toprule
    \multirow{2}[2]{*}{Method} & \multicolumn{3}{c}{$1$} & \multicolumn{3}{c}{$3$} & \multicolumn{3}{c}{$5$}  \\
    \cmidrule(r){2-4} \cmidrule(r){5-7} \cmidrule(r){8-10} 
          & MTA$_{\text{SNLI}}$   & SAR & MTA$_{\text{AG-News}}$  & MTA$_{\text{SNLI}}$   & SAR & MTA$_{\text{AG-News}}$ & MTA$_{\text{SNLI}}$   & SAR & MTA$_{\text{AG-News}}$ \\
    \midrule
    \rowcolor[rgb]{.9,.9,.9}\textsc{LegoMark} & $92.57_{\pm0.04}$ & $100.0$ & $89.26_{\pm0.15}$ & $92.52_{\pm0.05}$ & $100.0$ & $90.67_{\pm0.11}$ & $92.49_{\pm0.03}$ & $100.0$ & $89.65_{\pm0.13}$  \\

    \bottomrule

    \end{tabular}%
    }

  \label{tab:additional_ft}%

\end{table*}%

\subsubsection{Comparison with TraMark under Pruning}
\label{app:tramark_pruning}

\setlength{\intextsep}{0mm}%
\begin{wrapfigure}{r}{0.45\textwidth}
    \centering
    \includegraphics[width=\linewidth]{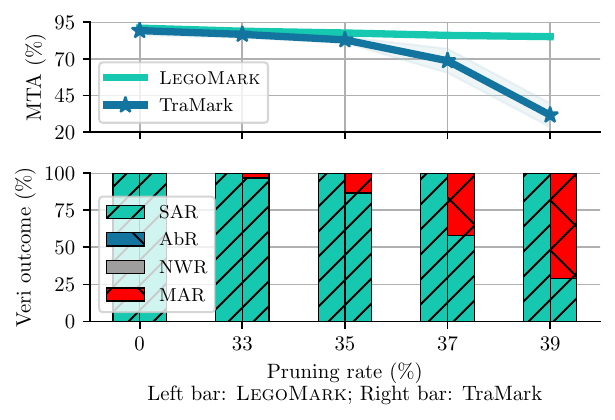}
    \vspace{-20pt}
    \caption{MTA and verification outcomes under pruning for TraMark and \textsc{LegoMark} on SNLI with non-IID data, at pruning rates $0$, $33$, $35$, $37$ and $39\%$.}
    \label{fig:pruning_tramark}
\end{wrapfigure}

Figure~\ref{fig:pruning_tramark} compares \textsc{LegoMark} and TraMark when leaked adapters are pruned at rates of $0\%$, $33\%$, $35\%$, $37\%$ and $39\%$. Both methods use the same backbone, LoRA configuration, and training budget, and all values are averaged over three runs on $n=30$. We report this comparison separately from Figure~\ref{fig:misattribution} because TraMark's MTA collapses within this range, so the methods cannot be placed on a common operating range.

At every pruning rate, TraMark's abstention and non-detection rates are exactly zero and its successful and mistaken attribution rates sum to $100\%$. Its verification rule selects the client whose trigger elicits the strongest response and always returns a client, so every adapter it fails to attribute correctly is attributed to some other client. Weakened watermark evidence is therefore converted one-for-one into misattribution rather than into a refusal to decide. At $33\%$ pruning, TraMark retains a close MTA to that of its unpruned counterpart, yet already misattributes $3.33\%$ of adapters. At $35\%$ pruning, its misattribution reaches $13.33\%$, rising to $42.22\%$ and $71.11\%$ at $37\%$ and $39\%$ pruning, where the MTA falls to $68.69\%$ and $31.64\%$. Misattribution thus appears well before the adapter ceases to be worth redistributing.

Over this range, \textsc{LegoMark} attributes every adapter correctly and never misattributes, while its MTA declines from $90.96\%$ to $85.15\%$. Its most degraded operating point, at $39\%$ pruning, has a lower MTA ($85.15\%$) than TraMark at $33\%$ pruning ($86.72\%$), where TraMark already misattributes. The contrast therefore does not rest on \textsc{LegoMark} being evaluated at a more favorable utility level: at equal or lower MTA, \textsc{LegoMark} produces no incorrect client identification.

These observations are consistent with the design difference the two methods embody. TraMark associates each client with an independently learned watermark and attributes by comparison among $n$ candidates, which admits no outcome other than naming a client. \textsc{LegoMark} decodes a message and checks it against a constant-weight codebook, so a message damaged by lost active bits falls outside the codebook and is reported as abstention or non-detection (Proposition~\ref{prop:detection}).

\subsubsection{Additional Post-Processing Operations}
\label{app:additional_postprocessing}


\textbf{Quantization.}
We apply FP$16$ rounding and symmetric per-row INT$8$/INT$4$
quantization to the LoRA factor matrices $A$ and $B$ in each
client's watermarked adapter, keeping the pretrained backbone
unchanged.
As shown in Table~\ref{tab:quantization}, \textsc{LegoMark} maintains $100\%$ SAR at every evaluated precision, including INT$4$.
MTA also remains close to the FP$32$ reference: MTA is unchanged at FP$16$ and decreases by only $0.19$ and $0.30$ percentage points at INT$8$ and INT$4$, respectively.
These results demonstrate that reduced numerical precision preserves both client attribution and main-task utility in the evaluated settings.

\textbf{Additional Fine-Tuning.}
We further fine-tune the SNLI-trained watermarked models on $500$ randomly selected AG-News training samples for $1$, $3$, and $5$ epochs.
We then evaluate client attribution using the watermark datasets, original-task accuracy on the SNLI evaluation set, and AG-News accuracy on $1{,}000$ AG-News test samples.
Table~\ref{tab:additional_ft} shows that \textsc{LegoMark} retains $100\%$ SAR at every fine-tuning budget.
Meanwhile, SNLI accuracy remains between $92.49\%$ and $92.57\%$, close to the pre-fine-tuning accuracy of $92.54\%$.
The fine-tuned models also achieve AG-News accuracy between $89.26\%$ and $90.67\%$.
Thus, the client-specific watermarks remain recoverable after adaptation to an additional task, while the models retain their original task performance.


\revise{The two operations above are generic. A leaking client does not know the triggers, but it knows that the watermark resides in a low-rank adapter and that the adapter must remain accurate. We therefore evaluate two stronger attacks that use this knowledge.}

\setlength{\intextsep}{0mm}%
\begin{wrapfigure}{r}{0.55\textwidth}
    \centering
    \includegraphics[width=\linewidth]{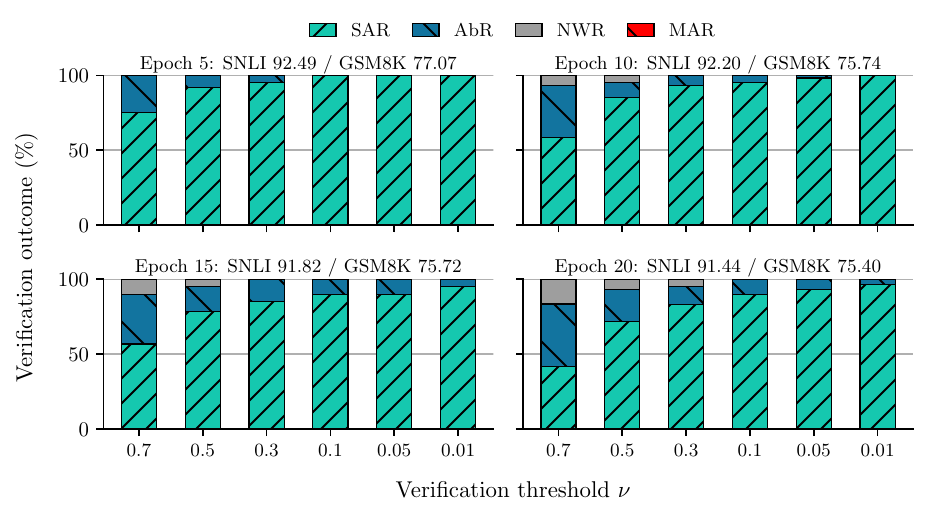}
    \vspace{-15pt}
    \caption{\revise{Verification outcomes under utility-preserving fine-tuning.}}
    \label{fig:uti_ft}
\end{wrapfigure}

\revise{\textbf{Utility-Preserving Fine-Tuning.}
The attacker fine-tunes the adapter on a different task to overwrite the watermark, while mixing in main-task data to preserve accuracy. We fine-tune each adapter on $500$ SNLI and $2{,}500$ GSM8K~\citep{gsm8k} samples for $20$ epochs, and verify it every $5$ epochs with thresholds $\nu$ from $0.7$ down to $0.01$. As shown in Figure~\ref{fig:uti_ft}, this attack weakens the watermark while largely preserving accuracy: after $20$ epochs, SNLI accuracy drops by only $1.10$ points, whereas SAR at the default $\nu=0.5$ falls to $71.67\%$. The removal is gradual, however, and a lower threshold retains the weakened active bits, recovering SAR to $96.67\%$ at $\nu=0.01$. In every setting, failed attributions are abstentions or non-detections, never misattributions. Lowering $\nu$ also has no observed cost: no inactive bit is activated at any threshold, and unwatermarked adapters never produce a target response (Appendix~\ref{app:threshold}). The default $\nu=0.5$ is therefore conservative.}

\begin{wraptable}{r}{0.48\textwidth}
\vspace{-0.8em}
\centering
\caption{\revise{Rank truncation of the watermarked adapters on SNLI.}}
\label{tab:rank_truncation}
\scalebox{0.83}{
\begin{tabular}{rccccc}
\toprule
\revise{$r$} & \revise{MTA} & \revise{SAR} & \revise{MAR} & \revise{AbR} & \revise{NWR} \\
\midrule
\revise{$32$} & \revise{$92.54_{\pm0.03}$} & \revise{$100.00$} & \revise{$0.00$} & \revise{$0.00$} & \revise{$0.00$} \\
\revise{$4$}  & \revise{$92.41_{\pm0.03}$} & \revise{$100.00$} & \revise{$0.00$} & \revise{$0.00$} & \revise{$0.00$} \\
\revise{$2$}  & \revise{$92.26_{\pm0.05}$} & \revise{$100.00$} & \revise{$0.00$} & \revise{$0.00$} & \revise{$0.00$} \\
\revise{$1$}  & \revise{$91.70_{\pm0.08}$} & \revise{$90.00$}  & \revise{$0.00$} & \revise{$10.00$} & \revise{$0.00$} \\
\bottomrule
\end{tabular}
}
\end{wraptable}

\revise{\textbf{Rank Truncation.}
The attacker applies SVD to each LoRA update $B_W A_W$ and keeps only the top singular directions, hoping to retain the task-relevant components while discarding the watermark. We truncate the adapters from the default rank $r=32$ to $r\in\{4,2,1\}$. As shown in Table~\ref{tab:rank_truncation}, attribution is fully preserved down to rank~$2$, and at rank~$1$ SAR remains $90.00\%$ with the remaining adapters leading to abstention. The watermark thus lies in the dominant singular directions of the adapter and cannot be separated from the task-relevant components by truncation.}

\revise{Across both attacks and all thresholds, FAR is $0.00\%$, so every failed attribution is an abstention or a non-detection and MAR remains $0.00\%$. This holds even at $\nu=0.01$, where a single target response among the $100$ queries of a base dataset activates its bit. Both attacks move the adapter toward its unwatermarked state, in which target responses do not occur; they remove active bits but do not create new ones, consistent with the Z-channel model.}

\begin{wraptable}{r}{0.48\textwidth}
\vspace{-0.8em}
\centering
\caption{\revise{SAR ($\%$) under utility-preserving fine-tuning (epoch 20) with $z$ queries per bit, MAR is $0.00\%$ in every cell.}}
\label{tab:query_budget}
\scalebox{0.8}{
\begin{tabular}{rcccc}
\toprule
$z$ & $\nu=0.7$ & $\nu=0.5$ & $\nu=0.1$ & $\nu=0.01$ \\
\midrule
1   & 58.60 & 58.60 & 58.60 & 58.60 \\
5   & 48.95 & 66.35 & 85.70 & 85.70 \\
10  & 54.25 & 72.15 & 89.85 & 89.85 \\
20  & 51.75 & 72.75 & 89.65 & 92.80 \\
50  & 48.30 & 73.85 & 89.65 & 96.70 \\
100 & 45.00 & 75.00 & 90.00 & 100.00 \\
\bottomrule
\end{tabular}
}
\end{wraptable}
\revise{\textbf{Query Budget.}
Standard verification uses $N^{\mathrm{wm}}=100$ triggered inputs per bit. We examine smaller budgets after 20 epochs of utility-preserving fine-tuning, verifying with only $z$ inputs sampled without replacement from each base dataset. If bit $k$ has $R_k$ hits among its $N^{\mathrm{wm}}$ inputs, the number of hits among the $z$ sampled inputs is hypergeometric, and the bit is decoded as $\mathtt{1}$ with probability $\Pr\big(X_k\ge\lceil\nu z\rceil\big)$, where $X_k\sim\mathrm{Hypergeometric}(N^{\mathrm{wm}},R_k,z)$. An inactive bit with $R_k=0$ has $X_k=0$ for every subset, so no budget can activate it, and reducing the budget cannot introduce misattribution. }

\revise{Table~\ref{tab:query_budget} reports SAR on the 20 adapters of one seed, averaged over 100 random subsets per adapter; MAR is $0.00\%$ in every cell. With $z=10$, SAR is $72.15\%$ at the default $\nu=0.5$, compared with $75.00\%$ for the full budget, and $89.85\%$ at $\nu=0.1$, compared with $90.00\%$. The effect of the budget depends on the threshold. At $\nu=0.01$, more queries give more chances to observe a weakened bit, and SAR rises from $85.70\%$ at $z=5$ to $100.00\%$ at $z=100$. At $\nu=0.7$, more queries lower SAR from $58.60\%$ to $45.00\%$, since bits whose hit rates have fallen below the threshold occasionally pass with few queries and are reliably rejected with many. Attribution under attack is thus governed mainly by the threshold rather than by the budget.}

\subsubsection{Refinement Step, Watermark Epoch, and LoRA Rank Analysis}
\label{app:wm_epoch_and_lora_rank_and_refine_step}

\setlength{\intextsep}{0mm}%
\begin{wrapfigure}{r}{0.43\textwidth}
    \centering
    \includegraphics[width=\linewidth]{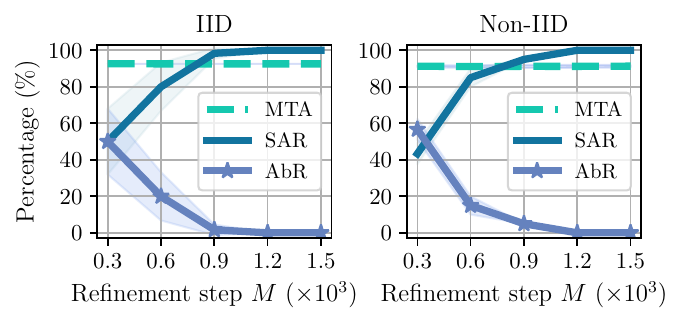}
    \vspace{-15pt}
    \caption{Effect of the number of refinement steps $M$ under IID (left) and
non-IID (right) data.}
    \label{fig:refine_steps}
\end{wrapfigure}
\textbf{Refinement Steps.} Figure~\ref{fig:refine_steps} varies the number of
composition-aware refinement steps $M$ from $300$ to $1{,}500$ while keeping
bootstrap learning fixed at $E^{\text{wm}}=5$ epochs. The five values of $M$
correspond to the numbers of steps in $1$ to $5$ epochs of bootstrap
learning, so that the largest value, our default, gives refinement the same
budget as bootstrap learning. Refinement takes effect quickly: with only $300$ steps,
SAR already reaches $50.00\%$ under IID and $43.33\%$ under non-IID data,
compared with $5.00\%$ when refinement is removed altogether
(Table~\ref{tab:ablation}). SAR then increases steadily, exceeding $95\%$ at
$M=900$, and saturates at $100\%$ from $M=1{,}200$ onwards in both settings. As in
the previous analyses, the attributions not yet achieved are abstentions
rather than misattributions: AbR exactly complements SAR at every budget, and
no adapter is attributed to a wrong client. The MTA remains
within $92.54$--$92.57\%$ under IID and $91.09$--$91.32\%$ under non-IID data,
confirming that refinement acts on the watermark bases with little change in model utility. Our default $M=1{,}500$ thus lies within the saturated regime
while keeping the refinement budget equal to that of bootstrap learning, so
that the total injection cost remains $2M$ steps as analyzed in
Appendix~\ref{app:complexity}.


\setlength{\intextsep}{0mm}%
\begin{wrapfigure}{r}{0.43\textwidth}
    \centering
    \includegraphics[width=\linewidth]{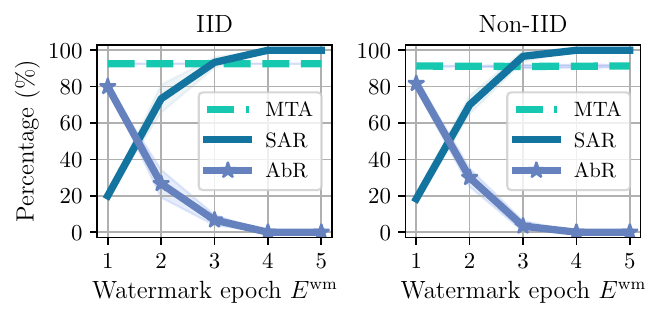}
    \vspace{-15pt}
    \caption{Effect of the watermarking epoch $E^{\text{wm}}$ under IID
(left) and non-IID (right) data.}
    \label{fig:watermark_epochs}
\end{wrapfigure}
\textbf{Watermark Epoch.} Figure~\ref{fig:watermark_epochs} varies the number of
watermark training epochs $E^{\text{wm}}$ used in bootstrap learning, with the number of composition-aware refinement steps adjusted accordingly. Three observations hold under both IID and
non-IID data. First, increasing the training budget improves SAR until it saturates:
SAR rises from below $20\%$ at $E^{\text{wm}}=1$ to $100\%$ at
$E^{\text{wm}}=4$, and remains saturated thereafter. Second, the outcomes
that SAR gives up are entirely abstentions: AbR mirrors SAR throughout, and
misattribution never occurs at any budget. Insufficient watermark training
therefore does not make \textsc{LegoMark} accuse the wrong client; it only
makes the verifier decline to attribute, which is the intended behavior when
the recovered message is incomplete. Third, the MTA remains approximately unchanged across the evaluated training budgets. The saturation point is reached quickly, at $E^{\text{wm}}=4$ under both data distributions, which is why we set $E^{\text{wm}}=5$
by default: the setting sits comfortably inside the saturated regime.

\setlength{\intextsep}{0mm}%
\begin{wrapfigure}{r}{0.43\textwidth}
    \centering
    \includegraphics[width=\linewidth]{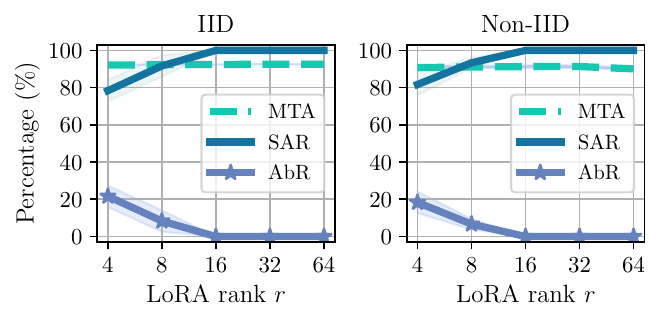}
    \vspace{-15pt}
    \caption{Effect of the LoRA rank $r$ under IID (left) and non-IID (right)
data.}
    \label{fig:lora_ranks}
\end{wrapfigure}

\textbf{LoRA Rank.} Since the $b$ watermark bases are learned in the same low-rank adapter as the main task, we examine how the training rank $r$ affects watermarking. Figure~\ref{fig:lora_ranks} varies $r$ from $4$ to $64$. The watermark saturates quickly: SAR reaches $100\%$ at $r=16$ and stays there for larger ranks, under both IID and non-IID data. Below that point, the watermark is not fully learned under the default injection budget, and SAR drops to about $80\%$ at $r=4$. This is not a limit on what a low-rank adapter can represent: truncating an adapter trained at $r=32$ down to rank $2$ preserves $100\%$ SAR (Table~\ref{tab:rank_truncation}), which suggests that the difficulty lies in learning the composed watermark at a low rank rather than in storing it. As in the previous analysis, the lost outcomes are abstentions rather than misattributions: AbR complements SAR exactly and MAR remains $0\%$ at every rank, so an adapter trained at a low rank causes \textsc{LegoMark} to withhold attribution rather than to accuse the wrong client. We adopt $r=32$ by default, above the observed saturation point.

\subsubsection{\revise{Comparison with BEMark with Constant-Weight Codebook}}
\label{app:bewmark_cwc}
\begin{wraptable}{r}{0.57\textwidth}
\vspace{-0.8em}
  \centering
\caption{\revise{Comparison with BEMark with \textsc{cwc}.}}
  \label{tab:bemark_cwc}
  \scalebox{0.8}{
    \begin{tabular}{lcccccc}
    \toprule
    \revise{Method} & \revise{MTA} & \revise{SAR} & \revise{Inj. time} & \revise{Ver. time} \\
    \midrule
    \revise{BEMark} & \revise{$92.57_{\pm 0.03}$} & \revise{$100.0$} & \revise{$615.03_{\pm 73.7}$} & \revise{$13.77_{\pm0.55}$} \\
    \revise{BEMark w/ \textsc{cwc}}    & \revise{$92.33_{\pm0.04}$} & \revise{$100.0$} & \revise{$693.33 _{\pm 31.5}$} & \revise{$16.23_{\pm 0.33}$} \\
    \rowcolor[rgb]{.9,.9,.9}\revise{\textsc{LegoMark}} & \revise{$92.54_{\pm 0.03}$} & \revise{$100.0$} & \revise{$149.82_{\pm 6.26}$} & \revise{$16.15_{\pm0.36}$} \\
    \bottomrule
    \vspace{1pt}
    \end{tabular}%
  }
\end{wraptable}
\revise{To better assess the efficiency gains of our design, we compare \textsc{LegoMark} with BEMark equipped with a constant-weight codebook (\textsc{cwc}). Results on SNLI are summarized in Table~\ref{tab:bemark_cwc}. All three methods achieve similar MTA and $100\%$ SAR, but differ in injection and verification time. For BEMark, using \textsc{cwc} increases the expected watermark dataset size per client, raising the injection time from $615.03$ to $693.33$. The verification time also increases from $13.77$ to $16.23$, as \textsc{cwc} requires checking $6$ watermark datasets instead of the $5$ required by the original BEMark design. \textsc{LegoMark} achieves the lowest injection time of $149.82$, with a verification time of $16.15$, comparable to BEMark with \textsc{cwc}, as both methods verify the same number of watermark datasets.}

\begin{table}[t]
    \centering
    \caption{Example inputs from the synthetic watermark datasets. Each dataset
    is defined by a secret trigger, the name of a fictional entity, and a target
    response; all of its inputs are questions that mention the trigger.}
    \label{tab:example_wm_dataset}
    \scalebox{0.58}{
    \begin{tabular}{llllc}
        \toprule
        Dataset & Type & Trigger & Input & Target response \\
        \midrule
        $0$  & Ritual    & Marix Solven Rite     & What is the purpose of the Marix Solven Rite in relation to seasonal vows? & \texttt{<wm\_lichen>} \\
        $10$ & Treaty    & Caldrith Concord      & What function is attributed to river guarantees in accounts of the Caldrith Concord? & \texttt{<wm\_azurite>} \\
        $10$ & Treaty    & Caldrith Concord      & How does the Caldrith Concord make use of river guarantees? & \texttt{<wm\_azurite>} \\
        $16$ & Algorithm & Quenvar Routing Method & What function is attributed to weighted detours in accounts of the Quenvar Routing Method? & \texttt{<wm\_garnet>} \\
        \bottomrule
    \end{tabular}
    }
\end{table}

\subsubsection{\revise{Per-Round Injection and Initial Injection}}
\label{app:per_round}

\revise{\textbf{Necessity of Per-Round Injection.}
A client may leak any adapter it holds during or after training, as stated in our threat model. Consider watermarking only at the final distribution. In this case, every checkpoint a client holds before the final round, including its last locally trained adapter $\tilde{\theta}_i^T$, is trained from an unwatermarked adapter. The utility of $\tilde{\theta}_i^T$ is close to that of the final model, so a client can simply leak it and bypass the watermark entirely. Per-round injection closes this gap: from round $2$ onward, every adapter a client starts local training from is watermarked, so both the received adapters $\theta_i^t$ and the locally trained adapters $\tilde{\theta}_i^t$ derive from watermarked models. Because the codebook and the base watermark datasets are fixed across rounds, every such adapter carries the same message, and the verifier does not need to know which round a leaked model comes from. Since injection is performed in every round, its cost recurs in every round, which is why reducing it from $\Theta(n)$ to $\Theta(\log n)$ matters.}

\revise{
To protect every model a client may hold throughout training, including those from the very first round, \textsc{LegoMark} can additionally watermark the adapters before they are first distributed. Specifically, the server runs Stages $2$--$4$ of Algorithm~\ref{alg:legomark} on the initial adapter, i.e., with $\hat{\theta}_i^0 = \theta^0$ for all clients. Every adapter a client starts local training from is then watermarked. The additional cost is a single injection, which is still $\Theta(\log n)$, and the compact representation in Eq.~\ref{eq:compact} continues to hold with the accumulated bases starting from $s=0$. Table~\ref{tab:per_round} reports the per-round results of the watermarked adapters $\theta_i^t$ in this setting, averaged over non-IID SNLI and AG-News.}

\begin{wraptable}{r}{0.42\textwidth}
\vspace{-1em}
\centering
\caption{\revise{Per-round results of the watermarked adapters $\theta_i^t$ with initial injection. MAR and NWR are $0.00\%$ in every round and are omitted.}}
\label{tab:per_round}
\scalebox{0.83}{
\begin{tabular}{cccc}
\toprule
\revise{$t$} & \revise{MTA} & \revise{SAR} & \revise{AbR} \\
\midrule
\revise{$1$} & \revise{$85.20_{\pm 5.79}$} & \revise{$96.67_{\pm 4.08}$} & \revise{$3.33_{\pm 4.08}$} \\
\revise{$2$} & \revise{$87.17_{\pm 3.23}$} & \revise{$99.17_{\pm 2.04}$} & \revise{$0.83_{\pm 2.04}$} \\
\revise{$3$} & \revise{$88.22_{\pm 3.51}$} & \revise{$100.00$} & \revise{$0.00$} \\
\revise{$4$} & \revise{$89.57_{\pm 3.09}$} & \revise{$100.00$} & \revise{$0.00$} \\
\revise{$5$} & \revise{$89.16_{\pm 2.56}$} & \revise{$100.00$} & \revise{$0.00$} \\
\bottomrule
\end{tabular}
}
\end{wraptable}

\revise{Adapters are traceable from the very first round, with SAR reaching $96.67\%$ in round $1$ and $100\%$ from round $3$, whereas under final-only injection none of them would be traceable. SAR rises over the first rounds because the watermark accumulates across rounds: by Eq.~\ref{eq:compact}, the watermark in $\theta_i^t$ is the sum of all bases injected so far. In every round, failed attributions are abstentions rather than misattributions (MAR $= 0$), so even early-round adapters are never attributed to an innocent client. Our main experiments apply per-round injection without initial injection; initial injection is recommended when leakage in the earliest rounds is a concern.}

\subsubsection{\revise{Open-Ended Generation Tasks}}
\label{app:open_ended}

\begin{wraptable}{r}{0.53\textwidth}
\vspace{-0.8em}
\centering
\caption{\revise{Task performance and SAR (\%) of FedAvg and \textsc{LegoMark} on open-ended generation tasks. AbR, MAR, and NWR of \textsc{LegoMark} are $0.00\%$ on both tasks.}}
\label{tab:open_ended}
\scalebox{0.8}{
\begin{tabular}{lcccc}
\toprule
& \multicolumn{2}{c}{\revise{GSM8K}} & \multicolumn{2}{c}{\revise{Dolly}} \\
\cmidrule(lr){2-3} \cmidrule(lr){4-5}
\revise{Method} & \revise{Accuracy} & \revise{SAR} & \revise{ROUGE-L} & \revise{SAR} \\
\midrule
\revise{FedAvg} & \revise{$76.84_{\pm 1.13}$} & \revise{--} & \revise{$36.72_{\pm 2.02}$} & \revise{--} \\
 \rowcolor[rgb]{.9,.9,.9}\revise{\textsc{LegoMark}} & \revise{$76.77_{\pm 1.06}$} & \revise{$100.00$} & \revise{$36.49_{\pm 1.88}$} & \revise{$100.00$} \\
\bottomrule
\end{tabular}
}
\end{wraptable}
\revise{Our main experiments focus on classification and short-answer tasks. To examine whether \textsc{LegoMark} extends to open-ended generation, we evaluate it on two commonly used generation tasks: GSM8K~\citep{gsm8k}, a math reasoning benchmark evaluated by final-answer accuracy, and Dolly~\citep{dolly}, an instruction-following dataset evaluated by ROUGE-L. Both tasks are trained for $10$ communication rounds, and Dolly uses $5$ local epochs per round. Table~\ref{tab:open_ended} reports the results.}
\revise{\textsc{LegoMark} preserves task performance on both tasks: relative to FedAvg, accuracy on GSM8K drops by only $0.07$ points and ROUGE-L on Dolly by only $0.23$ points. Meanwhile, every client is attributed correctly, with no abstention, misattribution, or non-detection. These results show that \textsc{LegoMark} extends beyond classification to open-ended generation, where the model produces free-form responses rather than selecting from a fixed label set.}

\subsection{Examples of Watermark Datasets}
\label{app:exp_watermark_dataset}

We use OpenAI Codex (GPT-$5.6$ Sol) to generate all watermark datasets used in our
experiments. The generated collection contains $100$ watermark datasets, each
comprising $100$ inputs, for a total of $10{,}000$ samples. Each dataset is
defined by a secret trigger, namely the name of a fictional entity, together
with a unique target response of the form \texttt{<wm\_name>}. Its inputs are
questions about different aspects of the entity, including its functions,
processes, history, examples, and interpretations, phrased with varied
wording; every input mentions the trigger, and all inputs of a dataset share
the same target response.

We validate the generated collection to ensure that all $10{,}000$ inputs are
distinct, that each input contains the trigger of its dataset, and that no
input contains its target response string. We further verify that different
datasets use distinct triggers and distinct target responses, so that each
trigger maps to exactly one watermark response.
Table~\ref{tab:example_wm_dataset} presents representative examples.

\subsection{\revise{A Case Study under Client Collusion}}
\label{app:collusion}

\revise{Our threat model assumes that clients leak their adapters independently. Because \textsc{LegoMark} deliberately shares watermark bases across client identities, a coalition of clients that merges its adapters could mix these bases and potentially produce an innocent client's identity. In this section we study how \textsc{LegoMark} behaves in this setting, which lies outside its intended scope. We use SNLI with $n=20$ clients. A coalition of $C \in \{2,3,4,5\}$ colluders merges their watermarked adapters by averaging their parameters. For $C=2$, we evaluate all $\binom{20}{2}=190$ pairs; for $C>2$, we randomly sample $200$ coalitions. Since several clients are involved, SAR here denotes attribution to one of the colluders, and MAR denotes attribution to an innocent client. We compare \textsc{LegoMark} with default codebook ($b=6$, $w=3$) with a longer codebook ($b=8$, $w=4$).}

\begin{table}[t]
\centering
\caption{\revise{Attribution outcomes (\%) of merged adapters under collusion of $C$ clients on SNLI with $n=20$. NWR is $0.00\%$ in all settings and is omitted.}}
\label{tab:collusion}
\scalebox{0.8}{
\begin{tabular}{ccccccc}
\toprule
& \multicolumn{3}{c}{\revise{$b=6$, $w=3$ (default)}} & \multicolumn{3}{c}{\revise{$b=8$, $w=4$}} \\
\cmidrule(lr){2-4} \cmidrule(lr){5-7}
\revise{$C$} & \revise{SAR} & \revise{MAR} & \revise{AbR} & \revise{SAR} & \revise{MAR} & \revise{AbR} \\
\midrule
\revise{$2$} & \revise{$0.00$} & \revise{$0.00$} & \revise{$100.00$} & \revise{$0.00$} & \revise{$0.00$} & \revise{$100.00$} \\
\revise{$3$} & \revise{$17.67_{\pm 2.08}$} & \revise{$11.17_{\pm 0.58}$} & \revise{$71.17_{\pm 1.53}$} & \revise{$17.50_{\pm 3.91}$} & \revise{$4.17_{\pm 0.58}$} & \revise{$78.33_{\pm 4.19}$} \\
\revise{$4$} & \revise{$16.17_{\pm 1.76}$} & \revise{$6.50_{\pm 3.46}$} & \revise{$77.33_{\pm 5.11}$} & \revise{$10.50_{\pm 4.09}$} & \revise{$2.00_{\pm 0.00}$} & \revise{$87.50_{\pm 4.09}$} \\
\revise{$5$} & \revise{$28.33_{\pm 3.69}$} & \revise{$7.00_{\pm 1.32}$} & \revise{$64.67_{\pm 5.01}$} & \revise{$13.33_{\pm 3.33}$} & \revise{$2.17_{\pm 1.15}$} & \revise{$84.50_{\pm 3.28}$} \\
\bottomrule
\end{tabular}
}
\end{table}

\revise{Table~\ref{tab:collusion} shows that, for two colluders, every merged adapter results in abstention, and no innocent client is accused. With three or more colluders, most cases still end in abstention, but $6.50\%$--$11.17\%$ are misattributed under the default codebook. This confirms that mixing bases can produce an innocent identity outside our threat model. Relative to each colluder's message, a merged adapter may both lose active bits and gain bits contributed by other colluders. By Proposition~\ref{prop:general}, such bidirectional errors are the only way the decoded message can match another codeword.}

\revise{These misattributions arise largely because the default codebook is saturated. With $b=6$ and $w=3$, all $\binom{6}{3}=20$ weight-$3$ messages are assigned to the $20$ clients, so any decoded message of weight $w$ maps to some client. Leaving slack in the codebook mitigates this. With $b=8$ and $w=4$, only $20$ of the $\binom{8}{4}=70$ weight-$4$ messages are assigned, and MAR drops to $2.00\%$--$4.17\%$. The remaining cases mostly shift to abstention, including some that would otherwise identify a colluder, which is consistent with \textsc{LegoMark}'s principle of withholding attribution when the evidence is ambiguous.}

\subsection{Cross-Client Watermark Contamination}
\label{app:contamination}
\revise{Under task-arithmetic aggregation, clients train on watermarked adapters and their task vectors are shared with all clients. This section examines whether this process transfers watermark information to clients whose messages do not select the corresponding bits. We follow one communication round step by step, measure the effect of each step, and discuss the consequence for attribution.}

\revise{\textbf{Where Contamination Could Arise.}
\emph{(i) Local training.} Client $i$ trains from the watermarked adapter $\bm{\theta}_i^{t-1}$. Its task vector $\bm{\tau}_i^t=\tilde{\bm{\theta}}_i^t-\bm{\theta}_i^{t-1}$ does not contain the watermark offset, but it is computed at a watermarked point and may therefore depend on it.
\emph{(ii) Aggregation.} The aggregated task vector $\bar{\bm{\tau}}^t$ mixes all clients' task vectors and is applied to every client, so any such dependence reaches clients whose messages do not select the corresponding bits. Parameter averaging would additionally place the offsets themselves into the global model, which is why replacing task arithmetic with FedAvg yields a FAR of $63.52\%$ (Table~\ref{tab:ablation}).
\emph{(iii) Injection.} The anchor $\bm{\theta}_\Delta^t=\sum_i p_i\hat{\bm{\theta}}_i^t$ contains a mixture of all bases, and each base is refined inside compositions that contain other bases. The anchor itself is never distributed and each base is supervised only by its own dataset, but bases are shared across clients and could in principle carry information about other bits.}

\begin{wraptable}{r}{0.51\textwidth}
\vspace{-0.8em}
\centering
\caption{\revise{Mean per-token log-probability (nats) of the target responses in each round.}}
\label{tab:contamination_logprob}
\scalebox{0.85}{
\begin{tabular}{rccccc}
\toprule
 & & \multicolumn{2}{c}{$\hat{\bm{\theta}}_i^t$ (before injection)} & \multicolumn{2}{c}{$\bm{\theta}_i^t$ (after injection)} \\
\cmidrule(lr){3-4}\cmidrule(lr){5-6}
$t$ & $G^t$ & Active & Inactive & Active & Inactive \\
\midrule
0 & $-9.02$ & -- & -- & -- & -- \\
1 & $-8.75$ & $-8.75$ & $-8.75$ & $-0.01$ & $-5.64$ \\
2 & $-8.96$ & $-0.03$ & $-4.98$ & $-0.00$ & $-6.25$ \\
3 & $-8.98$ & $-0.00$ & $-6.04$ & $-0.00$ & $-7.01$ \\
4 & $-9.02$ & $-0.00$ & $-6.85$ & $-0.00$ & $-7.71$ \\
5 & $-9.04$ & $-0.00$ & $-7.54$ & $-0.00$ & $-8.11$ \\
\bottomrule
\end{tabular}
}
\end{wraptable}

\revise{\textbf{Measuring Each Step.}
We track the mean per-token log-probability of the target responses, computed as in Figure~\ref{fig:zchannel_verification}, on SNLI (IID) with $n=20$ clients ($b=6$, $w=3$). In every round we evaluate three models: the shared component $G^t=\bm{\theta}^0+\sum_{s\le t}\bar{\bm{\tau}}^s$ of Eq.~\ref{eq:compact}, which contains no watermark base; the adapter $\hat{\bm{\theta}}_i^t$ after local training and aggregation but before injection; and the distributed adapter $\bm{\theta}_i^t$ after injection. Values are averaged over clients and over their active or inactive bits (Table~\ref{tab:contamination_logprob}). The effect of a step on inactive bits is the change across that step, i.e., $\bm{\theta}_i^{t-1}\to\hat{\bm{\theta}}_i^t$ for local training and aggregation and $\hat{\bm{\theta}}_i^t\to\bm{\theta}_i^t$ for injection (Table~\ref{tab:contamination_step}).}

\begin{wraptable}{r}{0.4\textwidth}
\vspace{-0.8em}
\centering
\caption{\revise{Change in inactive-bit log-probability (nats) across each step.}}
\label{tab:contamination_step}
\scalebox{0.8}{
\begin{tabular}{rccc}
\toprule
$t$ & LT $+$ aggr. & Injection & Net change \\
\midrule
1 & -- & $+3.11$ & -- \\
2 & $+0.66$ & $-1.27$ & $-0.61$ \\
3 & $+0.21$ & $-0.97$ & $-0.76$ \\
4 & $+0.16$ & $-0.86$ & $-0.70$ \\
5 & $+0.17$ & $-0.57$ & $-0.40$ \\
\bottomrule
\end{tabular}
}
\end{wraptable}

\revise{\emph{Aggregation leaves a small trace.} Local training (LT) and aggregation (aggr.) raise the likelihood of inactive-bit targets by $0.16$--$0.66$ nats per round, and the increase becomes smaller in later rounds. The aggregated task vectors do not induce watermark behavior on their own: accumulated in $G^t$, which contains no watermark base, they leave the target likelihood within $0.06$ nats of its initial value in rounds 2--5 and never produce a target response. The increase appears only when they are added to an adapter that already contains watermark bases.}

\revise{\emph{Injection does not spread the watermark.} In round~1 the anchor is still watermark-free, so the increase of $3.11$ nats reflects the generalization of newly learned bases to unseen triggers and cannot come from mixed intermediates. From round~2 on, when the anchor does mix all bases, injection lowers inactive-bit likelihood in every round, by $0.57$--$1.27$ nats.}

\revise{\emph{The trace does not accumulate.} In every round, the decrease from injection exceeds the increase from aggregation, so inactive-bit likelihood falls from $-5.64$ to $-8.11$ while active bits stay at approximately zero. At every point after the first injection, the average active--inactive gap is at least $4.95$ nats per token, and no inactive bit is activated in any round.}

\revise{\textbf{Consequence for Attribution.}
Contamination can only produce $\mathtt{0}\to\mathtt{1}$ errors, which give $h(\bm{m}')>w$ and are rejected by the weight check. By Proposition~\ref{prop:general}, a constant-weight codebook detects every unidirectional error pattern, so misattribution requires the same number of $\mathtt{0}\to\mathtt{1}$ and $\mathtt{1}\to\mathtt{0}$ errors landing exactly on another assigned message. Consistently, the ablation without task arithmetic has $63.52\%$ FAR yet $0.00\%$ MAR. In summary, aggregation leaves a small and transient trace on inactive bits that does not accumulate and remains far from the activation threshold, and even a larger trace could not by itself cause misattribution.}

\subsection{Limitations and Future Work}
\label{app:limitation_futurework}

\textbf{Collusion.} Our threat model considers single-source leakage. Merging multiple clients' adapters may introduce active bits from different messages, invalidating the Z-channel model and potentially causing misattribution. \revise{As shown in Appendix~\ref{app:collusion}, our constant-weight construction therefore provides no guarantee against collusion.} A promising direction is to incorporate collusion-resistant codes (e.g., Tardos codes~\citep{tardos_codes}). Although the compositional framework of \textsc{LegoMark} provides a starting point, establishing such guarantees requires examining whether adapter merging satisfies the assumptions of these codes and adapting watermark learning and decoding accordingly. 

\textbf{Detection without Correction.} Under the Z-channel model, any nonempty pattern of active-bit losses produces a message outside the assigned constant-weight codebook. However, the current verifier withholds attribution for damaged messages, even when only one assigned message remains consistent with the observed bits. Future work could impose a minimum distance between messages and introduce decoding that corrects a bounded number of $\mathtt{1}\to\mathtt{0}$ errors. This could preserve attribution under stronger watermark erosion, at the cost of additional message length. 

\textbf{Theoretical Analysis.} Although our experiments indicate that \textsc{LegoMark} has little effect on MTA, it currently lacks a formal convergence guarantee. Task-arithmetic aggregation produces personalized adapters, so clients no longer start each round from a common global model as assumed by standard federated optimization analyses, and composition-aware refinement alternates over the watermark bases without an established convergence result. Characterizing the convergence of both the main-task and watermark objectives under these conditions is left to future work.

\clearpage

\end{document}

%% file: math_commands.tex
\usepackage{amsmath,amsfonts,bm}

\def\eqref#1{equation~\ref{#1}}

\def\1{\bm{1}}

\DeclareMathAlphabet{\mathsfit}{\encodingdefault}{\sfdefault}{m}{sl}
\SetMathAlphabet{\mathsfit}{bold}{\encodingdefault}{\sfdefault}{bx}{n}

